\documentclass[12pt]{article}
\usepackage{calc}
\usepackage{amsmath}
\usepackage{graphicx,psfrag,epsf}
\usepackage{enumerate}
\usepackage{natbib}

\newcommand{\blind}{0}

\usepackage[utf8]{inputenc} % allow utf-8 input
\usepackage[T1]{fontenc}    % use 8-bit T1 fonts
\usepackage{hyperref}       % hyperlinks
\usepackage{url}            % simple URL typesetting
\usepackage{booktabs}       % professional-quality tables
\usepackage{amsfonts}       % blackboard math symbols
\usepackage{subcaption}     % subfigure environment
\usepackage{amsthm}         % theorem environments, including assumption
\usepackage{nicefrac}       % compact symbols for 1/2, etc.
\usepackage{microtype}      % microtypography
\usepackage{lipsum}
\usepackage{xcolor}
\usepackage{algorithm}
\usepackage{algpseudocode}
\usepackage{bbm}
\usepackage{graphicx}
\usepackage{subcaption}
\usepackage{adjustbox}   % trim by fractions of the image size
\usepackage{float}

\usepackage{multirow}
\graphicspath{ {./images/} }

\newtheorem{example}{Example}

\newtheorem{lemma}{Lemma}
\newtheorem{proposition}{Proposition}

\newtheorem{assumption}{Assumption}
\newtheorem{definition}{Definition}

\begin{document}

\def\spacingset#1{\renewcommand{\baselinestretch}%
{#1}\small\normalsize} \spacingset{1}

%%%%%%%%%%%%%%%%%%%%%%%%%%%%%%%%%%%%%%%%%%%%%%%%%%%%%%%%%%%%%%%%%%%%%%%%%%%%%%

\if0\blind
{
  \title{\bf A Gibbs–Stein Discrepancy for Assessing Sample Quality in Binary Spaces}

  \author{
    Narayan Srinivasan$^{1,2}$\thanks{narayanseshadri.srinivasan@hdr.qut.edu.au}
    \and
    Christopher Drovandi$^{1,2}$
    \and
    Leah South$^{1,2}$\thanks{l1.south@qut.edu.au}
  }

  \date{
    $^1$School of Mathematical Sciences, Queensland University of Technology (QUT), Brisbane, Australia\\
    $^2$QUT Centre for Data Science, Brisbane, Australia
  }

  \maketitle
}
\fi

\if1\blind
{
  \bigskip
  \bigskip
  \bigskip
  \begin{center}
    {\LARGE\bf Title}
\end{center}
  \medskip
} \fi

\bigskip
\begin{abstract}

Sampling from high-dimensional binary distributions (for example, posteriors) is a central challenge in statistics, machine learning and molecular simulation, arising in variable selection for Bayesian regression, Ising models and network models, amongst other settings. Despite substantial work on Markov chain Monte Carlo and importance-sampling methods for binary targets, systematic tools for evaluating the approximation quality provided by the samples remain limited. We aim to address the drawbacks in current diagnostics by developing the Gibbs--Stein discrepancy as a principled and practical diagnostic tool to measure sample quality. The Gibbs--Stein operator is particularly appealing because it relies only on full conditional distributions and avoids the instability caused by unbounded probability ratios involved in other discrete Stein discrepancies. We describe mild conditions under which the associated discrepancy is shown to be separating and convergence-determining. Further, theory is provided linking the Gibbs--Stein discrepancy with polynomial and exponential Hamming kernels to discrepancies in mixed moments, alongside the first explicit spectral decomposition of a discrete kernel Stein discrepancy. This interpretation yields guidance on the choice of polynomial order and kernel bandwidth, and motivates a scalable random-feature Stein discrepancy. Finally, the proposed methodology is validated empirically on Ising models and Bayesian variable selection problems across a range of correlation structures. 

\end{abstract}

\noindent%

\spacingset{1.2}
\section{Introduction}
\label{sec:intro}

Many modern Bayesian computation problems involve posterior distributions defined on binary spaces. Given $n$ samples $\{\mathbf{x}^{(i)}\}_{i=1}^n$ from a posterior distribution over $\{-1,+1\}^d$ (or equivalently $\{0,1\}^d$), where $d$ is the number of binary coordinates, the goal\footnote{It is simple to extend to weighted samples $Q = \sum_{i=1}^{n} w^{(i)} \delta_{\mathbf{x}^{(i)}}$ where $\sum_{i=1}^n w^{(i)} = 1$, but we focus on unweighted samples to avoid unnecessary complexity.} is to assess the quality of $Q = \frac{1}{n}\sum_{i=1}^{n} \delta_{\mathbf{x}^{(i)}}$
in targeting the posterior distribution $\pi$.  Important applications include Bayesian variable selection \citep{chipman_practical_2001, SSVS, Mitchell01121988}, molecular simulation \citep{Niss2005}, random graph and network models \citep{reinert_approximating_2019, xu_stein_2021} and energy-based models \citep{LeCun2006ATO, Grathwohl2019YourCI}.  Substantial effort has been devoted to designing efficient sampling algorithms for these settings \citep[see e.g.][]{zanella_informed_2020, zhang_langevin-like_2022, zanella_scalable_2019, grathwohl_oops_2021,Chang2026}. Despite advances in sampling methods for binary spaces, assessing the quality of the resulting samples remains challenging. Indeed, reliable assessment of posterior approximations has been identified as one of the three ``grand challenges in Bayesian computation'' \citep{ISBABulletin}.

Theoretical measures of the distance between distributions, such as total variation distance or Wasserstein distance \citep{muller_integral_1997}, are rarely computable for problems of practical interest. In practice, convergence assessment frequently relies on low-dimensional summary statistics, trace plots, or comparisons with reference solutions that are unavailable for realistic applications \citep{goshvadi_discs_2023,titsias_hamming_2017,zanella_informed_2020}. Standard convergence diagnostics such as effective sample size \citep{ess} and multi-chain variance-based measures \citep{Vats2018RevisitingTG, 10.1214/ss/1177011136} are limited to samplers that asymptotically target the posterior.  Further, they can often be difficult to interpret in large binary spaces. Our approach is agnostic to how the samples are generated, applying to Markov chain Monte Carlo (MCMC) output \citep{robert_monte_2004}, to weighted samples from importance sampling schemes \citep{schafer_sequential_2013, zanella_scalable_2019} and even to a deterministically chosen set of samples.

Stein discrepancies \citep{gorham_measuring_2015} provide a principled framework for addressing challenges in measuring sample quality by quantifying how well the samples $\{\mathbf{x}^{(i)}\}_{i=1}^n$, represented through the empirical distribution $Q$, approximate the target $\pi$. A key advantage of Stein discrepancies is that they can be computed when the target is only known up to a normalising constant, making them particularly attractive in Bayesian inference and other problems where the normalising constant is intractable. Unlike classical convergence diagnostics and variance-based measures, Stein discrepancies directly assess the discrepancy between the empirical sample distribution and the target distribution. As a result, they have found applications beyond convergence assessment, including hyperparameter tuning \citep{gorham_measuring_2020}, goodness-of-fit testing \citep{chwialkowski_kernel_2016, liu_kernelized_2016}, and the evaluation of scalable biased Monte Carlo methods \citep{anastasiou_steins_2021, nemeth_stochastic_2021}. The central idea is constructing a Stein operator with zero expectation under the target. Deviations from this identity under the empirical distribution give a computable measure of sample quality. In practice, the kernel Stein discrepancy (KSD) \citep{gorham_measuring_2020} has emerged as one of the most widely adopted approaches. By combining Stein operators with reproducing kernel Hilbert spaces, KSD yields a closed-form discrepancy that enjoys strong theoretical guarantees \citep{anastasiou_steins_2021}.

Directly extending existing Stein methodology to discrete spaces is difficult because gradient-based Stein operators are no longer available. The discrete kernel Stein discrepancy (DKSD) of \citet{yang_goodness--fit_2018} addresses this issue by replacing the continuous gradient with a discrete difference operator. However, this approach depends on probability ratios between neighbouring states which can become extremely large when the support of the target distribution does not match the samples \citep{shi_gradient_2022, kanagawa_kernel_2023}. More generally, discrete Stein operators can be constructed from generators of discrete-state Markov processes \citep{Barbour1990, anastasiou_steins_2021}. This perspective has led to a growing family of discrete Stein methods \citep{shi_gradient_2022}. For example, the Zanella--Stein operator \citep{hodgkinson_reproducing_2021} can be viewed as the generator of the Zanella process \citep{zanella_informed_2020}. Combined with suitable kernels, this yields the Zanella kernel Stein discrepancy (ZKSD) \citep{baum_kernel_2023,amin_kernelized_2023}. While Stein-based methods provide broadly applicable tools, they have potential practical limitations in high-dimensional binary settings. In particular, Zanella-type constructions require the specification of an appropriate neighbourhood structure, which is often highly problem-dependent and may require substantial effort to design \citep{baum_kernel_2023, amin_kernelized_2023}. Although these Stein operators apply to binary spaces, the binary setting has received little dedicated attention; it is not well established which operator, neighbourhood or kernel choices are appropriate.

We develop the Gibbs--Stein discrepancy for discrete target distributions as a tool for assessing sample quality on binary spaces. The construction is based on the random-scan Gibbs (i.e.\ Glauber dynamics) transition kernel \citep{reinert_approximating_2019,bresler_steins_2019} and exploits the full conditional distributions used in Gibbs sampling. As a result, the proposed Stein operator depends only on full conditional distributions, avoiding the unstable probability-ratio calculations common in many existing discrete Stein discrepancies \citep{shi_gradient_2022, baum_kernel_2023}. Moreover, the neighbourhood structure is implicitly defined by the neighbourhood design on the Gibbs-step. \citet{xu_stein_2021} employed the same Stein operator for exponential random graph models and developed a goodness-of-fit test for a single observation. However, their method lacks interpretation advice relevant to the general binary setting. To our knowledge, this is the first work to use the Glauber dynamics Stein operator to measure the quality of a collection of Monte Carlo samples.

Our contributions are as follows. First, we construct a kernelised Gibbs--Stein discrepancy (GSD) from the random-scan Gibbs (Glauber) transition kernel. The GSD is broadly applicable to models for which Gibbs sampling is feasible and does not require the normalising constant. We show that on binary spaces the GSD is the ZKSD with Barker balancing and a single-flip neighbourhood, up to a normalising constant. We describe the mild conditions on the target and the kernel under which the GSD is separating, that is $\mathrm{GSD}=0$ if and only if $Q=\pi$, and convergence-determining. Further, for Walsh polynomial kernels of order $r$ \citep{walsh, walsh_MC}, we derive a closed-form GSD computable in linear time in the number of samples. We show that for product Bernoulli targets, polynomial GSD vanishes if and only if all mixed moments of order at most $r$ agree between $\pi$ and $Q$, and further for uniform targets, we show that the polynomial GSD is a weighted Euclidean distance between moments. For the exponential Hamming kernel, which is separating and convergence-determining, we provide the first spectral decomposition of a discrete KSD which leads to practical tuning advice and a fast random-feature approximation. Through empirical investigations involving Ising models and Bayesian variable selection problems, we demonstrate that the proposed methodology provides a practical alternative to existing discrete Stein discrepancies in binary settings.

Section~\ref{sec:Background} reviews MCMC methods for binary spaces and existing measures of sample quality. Section~\ref{sec:method_gibbs} develops the Gibbs--Stein operator and introduces the kernelised Gibbs--Stein discrepancy (GSD). Section~\ref{sec:method_gibbs} also establishes its main theoretical properties and introduces a random-feature approximation of the GSD. Section~\ref{sec:exp} studies its empirical behaviour on Ising and Bayesian variable selection models, demonstrating its ability to assess sampler convergence and sample quality. Section~\ref{sec:conc} concludes with a discussion of practical implications and directions for future work.

\section{Background}
\label{sec:Background}

\paragraph{Notation.}
Throughout, $\mathcal{X}=\{-1,+1\}^d$ denotes the $d$-dimensional binary state space and $[d]:=\{1,\ldots,d\}$. When a problem is more naturally coded in $\{0,1\}^d$, as in variable selection (Example~\ref{ex:bvs}), we identify the $\{0,1\}^d$-coded space through $\gamma_i=(x_i+1)/2$. Elements of $\mathcal{X}$ are denoted in bold, $\mathbf{x}=(x_1,\dots,x_d)$, and for $i\in[d]$ we write $\mathbf{x}_{-i}=(x_1,\dots,x_{i-1},x_{i+1},\dots,x_d)$. For $a\in\{-1,+1\}$, $\mathbf{x}_{a,-i}$ denotes $\mathbf{x}$ with its $i$th coordinate set to $a$,
\[
\mathbf{x}_{-1,-i} = (x_1, \dots, x_{i-1}, -1, x_{i+1}, \dots, x_d), \qquad \mathbf{x}_{1,-i} = (x_1, \dots, x_{i-1}, 1, x_{i+1}, \dots, x_d),
\]
so that $\mathbf{x}_{-x_i,-i}$ is $\mathbf{x}$ with its $i$th coordinate flipped. Superscripts in parentheses index samples or iterations only: $\{\mathbf{x}^{(i)}\}_{i=1}^n$ denotes a sample of size $n$ and $\{\mathbf{X}^{(t)}\}_{t\ge 0}$ a Markov chain. %The Hamming distance is $d_H(\mathbf{x},\mathbf{y})=\sum_{i=1}^d \mathbbm{1}\{x_i\neq y_i\}$, and 
For any $S\subseteq[d]$ the Walsh monomial is $W_S(\mathbf{x})=\prod_{j\in S}x_j$, with $W_\emptyset\equiv 1$.% and $S\setminus i := S\setminus\{i\}$.

The target distribution on $\mathcal{X}$ is denoted $\pi$, where the normalising constant $Z$ in $\pi=\tilde\pi/Z$ is not required. The distribution of the samples whose quality is being assessed is denoted $Q$, and $\mathbb{E}_\mu$ denotes expectation under a distribution $\mu$. The full conditionals of $\pi$ are $\pi(x_i\mid\mathbf{x}_{-i})$.

Since $\mathcal{X}$ is finite, every function $f:\mathcal{X}\to\mathbb{R}$ is bounded and continuous with respect to the discrete topology; we write $\mathcal{F}$ for the space of all such functions. A Markov transition kernel $P$ on $\mathcal{X}$ acts on $h\in\mathcal{F}$ by $(Ph)(\mathbf{x})=\sum_{\mathbf{x}'\in\mathcal{X}}P(\mathbf{x},\mathbf{x}')h(\mathbf{x}')$; note the letter $P$ is reserved for transition kernels and not for the target. The notation $I$ denotes the identity operator and $\mathcal{A}=P-I$ the associated Stein operator. For operators $A_1, A_2$ on $\mathcal{F}$, $A_1 \otimes A_2$ denotes their tensor product, acting on $f : \mathcal{X} \times \mathcal{X} \to \mathbb{R}$ by
\[
(A_1 \otimes A_2) f(\mathbf{x},\mathbf{y}) = \big(A_1 f_2(\cdot, \mathbf{y})\big)(\mathbf{x}), \qquad \text{where } f_2(\mathbf{x},\mathbf{y}) = \big(A_2 f(\mathbf{x}, \cdot)\big)(\mathbf{y}),
\]
and $\mathcal{A}_{\mathbf{x}}\mathcal{A}_{\mathbf{y}}:=\mathcal{A}\otimes\mathcal{A}$ indicates the argument on which each factor acts. %For function spaces $H_1$ and $H_2$, $H_1 \otimes H_2$ denotes their tensor product space. 
Finally, $k:\mathcal{X}\times\mathcal{X}\to\mathbb{R}$ denotes a positive-definite kernel with reproducing kernel Hilbert space (RKHS) $\mathcal{H}_k$.%\textcolor{red}{, and $k_G$ the corresponding Gibbs--Stein kernel defined in Section~\ref{sec:kernelized_gibbs}}.

\subsection{Binary State Space}

Binary-valued latent structures arise naturally in a wide range of statistical models, where each component takes a value of either $+1$ or $-1$ (alternatively $0$ and $1$). The target distribution is defined over the space $\mathcal{X} =\{-1,+1\}^d$. Such binary target distributions are commonly used to encode inclusion/exclusion decisions, activation states, or pairwise interactions across a collection of variables. 

We motivate our methodology through two canonical examples: the Ising model, representing spatially structured binary interactions, and Bayesian variable selection, where binary indicators define a combinatorial model space.

\begin{example}[General Ising model]
\label{ex:ising}

Let $G = (V,E)$ be an arbitrary undirected graph with vertex set
$V = \{1,\dots,d\}$ and edge set $E \subseteq \bigl\{\{i,j\} : i,j \in V,\ i \neq j\bigr\}$. Here, consider the state space $\mathcal{X} = \{-1,1\}^d$. For each configuration $\mathbf{x} = (x_i)_{i=1}^d \in \mathcal{X}$, define
the target distribution \citep[Section~3.3]{levin_markov_2017}
\begin{equation}
\pi(\mathbf{x})
=
\frac{1}{Z}
\exp\left(
\sum_{i=1}^d \alpha_i x_i
+
\sum_{\{i,j\}\in E} \lambda_{ij} x_i x_j
\right),
\label{eqn:general_ising}
\end{equation}
where $\alpha_i \in \mathbb{R}$ are node bias parameters,
$\lambda_{ij} \in \mathbb{R}$ are pairwise interaction parameters,
and $Z$ is the normalising constant
\[
Z
=
\sum_{\mathbf{x} \in \mathcal{X}}
\exp\left(
\sum_{i=1}^d \alpha_i x_i
+
\sum_{\{i,j\}\in E} \lambda_{ij} x_i x_j
\right).
\]
Positive values of $\lambda_{ij}$ encourage neighbouring variables to take the same value, while negative values encourage disagreement. This model was originally developed to study ferromagnetism and has since been applied in physics, computer science and image analysis.

\end{example}

\begin{example}[Bayesian Variable Selection]
\label{ex:bvs}
Consider a standard Gaussian linear regression model with $d$ covariates,
\begin{equation}
Y \sim \mathcal{N}_m(X\beta,\sigma^2 I_m),
\label{eqn:bvs-linear-model}
\end{equation}
where \(Y \in \mathbb{R}^m\), \(X \in \mathbb{R}^{m\times d}\), \(\beta \in \mathbb{R}^d\), and \(\sigma^2>0\). In Bayesian variable selection, each configuration \(\gamma=(\gamma_1,\dots,\gamma_d)\) represents a subset of predictors, with \(\gamma_j=1\) indicating inclusion of predictor \(j\). Conditional on \(\gamma\), the model is
\begin{equation}
Y \mid \beta_\gamma,\sigma^2,\gamma
\sim
\mathcal{N}_m(X_\gamma \beta_\gamma,\sigma^2 I_m),
\label{eqn:bvs-submodel}
\end{equation}
where \(X_\gamma\) is the submatrix corresponding to the active predictors. The target distribution is the posterior distribution \(\pi(\gamma \mid Y) \propto g(\gamma)\), where \(g(\gamma)\) is the marginal posterior obtained after integrating out the regression coefficients and variance parameters. Details and derivations of \(g(\gamma)\) are provided in Appendix~\ref{app:bvs}, including the form for the full conditional distribution \(\pi(\gamma_i \mid Y,\gamma_{-i})\) in \eqref{eqn:bvs-conditional}. Sampler development for this model has received considerable attention \citep[see e.g.][]{chipman_practical_2001,zanella_scalable_2019,zhou_dimension-free_2022}, and applications are numerous, including genome-wide association studies.

%Gibbs samplers for this model update one coordinate \(\gamma_i\) at a time using the full conditional distribution \(\pi(\gamma_i \mid Y,\gamma_{-i})\), whose explicit form is given in Appendix~\ref{app:bvs}; see \eqref{eqn:bvs-conditional}. Consequently, the resulting Markov chain evolves on the binary state space \(\{0,1\}^d\).
\end{example}

\subsection{Samplers for Binary Posteriors}
\label{sec: Samplers}
\label{sec:Glauber}

Inference for binary spaces can be challenging. In most cases, the target distribution is defined over an exponentially large discrete state space of size $2^d$, leading to a highly structured but combinatorially large state space. Computing expectations under the target is especially challenging for large $d$ settings since direct enumeration over $2^d$ states is not feasible. Consequently, as elaborated in the introduction, the normalising constant is typically intractable, which prevents direct evaluation of probabilities.

Inference for binary posteriors typically relies on Monte Carlo sampling, which has several challenges. The posterior landscape is often highly multimodal due to strong dependencies between variables, making it difficult for standard algorithms to explore efficiently. Since there is no multivariate binary family that can be easily parametrised by its first and second moments in the same way as the multivariate normal distribution, the construction of suitable proposal distributions for sampling schemes has remained challenging \citep{schafer_sequential_2013}. Additionally, the discrete nature of the space precludes the use of gradient-based methods that are typical in continuous settings, requiring instead carefully designed local moves or auxiliary constructions \citep{zanella_informed_2020, titsias_hamming_2017}. Tempered Gibbs and related update schemes are used but may suffer from slow mixing in high dimensions or under strong dependence \citep{zanella_scalable_2019, grathwohl_oops_2021}. %Since exact posterior probabilities of the states are not available, evaluating the sampling quality remains an open challenge. 

A large and diverse collection of samplers has been developed for distributions on binary spaces. Before reviewing these, we provide more detail on random-scan Gibbs (i.e.\ Glauber) dynamics and the Zanella process, as their operators are used in our proposed Stein discrepancy and an existing Stein operator for discrete spaces, respectively.

Random-scan Gibbs, also known as Glauber dynamics, is the discrete-time Markov chain that, at each iteration, selects a coordinate $i$
uniformly at random from $[d]$, and updates the $i$-th component according to the
full conditional distribution under $\pi$ and holds all other coordinates fixed. The transition kernel is
\begin{equation}
\label{eqn:glauber-kernel}
P(\mathbf{x},\mathbf{x}') =
\begin{cases}
\dfrac{1}{d}\,\pi(x'_i \mid \mathbf{x}_{-i}), & \mathbf{x}' = \mathbf{x}_{-x_i,-i} \text{ for some } i,\\[2mm]
\dfrac{1}{d}\displaystyle\sum_{j=1}^d \pi(x_j \mid \mathbf{x}_{-j}), & \mathbf{x}' = \mathbf{x},\\[2mm]
0, & \text{otherwise},
\end{cases},
\end{equation}
for all $\mathbf{x},\mathbf{x}'\in\mathcal{X}$ \citep[Section~3.3]{levin_markov_2017}. %Thus, transitions are restricted to states differing in at most one coordinate, i.e.\ $\mathbf{x}' \in \{\mathbf{x}_{-1,-i},\mathbf{x}_{1,-i}\}$ for some $i$.
By construction, $\pi$ is invariant for $P$, and in fact $P$ is reversible with respect to $\pi$.
%Glauber dynamics is equivalent to the random-scan Gibbs sampler commonly used in MCMC. However,
It is well established that Glauber dynamics can mix slowly for multimodal or strongly correlated targets \citep{schafer_sequential_2013,titsias_hamming_2017}.

A large number of extensions to Gibbs sampling have been proposed. 
The Hamming Ball sampler \citep{titsias_hamming_2017} improves mixing in high-dimensional discrete spaces by sampling constructed auxiliary variables that enable efficient Gibbs sampling of slices of the model. The tempered Gibbs sampler \citep{zanella_scalable_2019} and related approaches combine the fast exploration advantages of importance sampling within the Gibbs scheme. These methods avoid being trapped in high-probability modes by sampling over the flattened posterior and adjusting importance weights, which consequently encourage exploration of multiple modes.

In continuous spaces, efficient gradient-based MCMC proposals stem largely from approximating continuous-time stochastic processes \citep{roberts_exponential_1996, welling_bayesian_2011, nemeth_stochastic_2021}. On discrete spaces these diverse notions collapse to Markov jump processes, motivating the locally balanced proposals \citep{zanella_informed_2020} for Metropolis--Hastings (MH) algorithms. For each state $x \in \mathcal{X}$, let $\partial x \subset \mathcal{X}$ denote the set of states reachable from $x$ by a single local move. These neighbourhood relations induce a graph structure on the discrete state space. The Zanella process is a continuous-time Markov jump process with transition rates
\[
R(x,y)=g\left(\frac{\pi(y)}{\pi(x)}\right), \qquad y\in\partial x,
\]
where $g$ is a balancing function satisfying $g(t)=tg(1/t)$. A key advantage of the Zanella framework is that it exploits the local discrete structure of the target distribution, allowing the sampler to make informed moves through the state space rather than relying on uninformed random-walk proposals. Common choices of balancing function include the Metropolis function $g(t)=\min(1,t)$ and the Barker function $g(t)=t/(1+t)$. 

Several variants and extensions of the Zanella process \citep{power_accelerated_2019, zhang_langevin-like_2022, chang_rapidly} and faster algorithms such as Gibbs-with-Gradients \citep{grathwohl_oops_2021} have been proposed for high-dimensional discrete distributions. Potentially faster and scalable extensions of the tempered Gibbs sampler have also been developed \citep{jankowiak_bayesian_2022}.

Given the plethora of samplers available, it is necessary to develop diagnostics to assess if samplers have explored the target distribution sufficiently and to compare samplers.

\subsection{Diagnostics for Binary Space Samplers}

Unfortunately, evaluating convergence in discrete and binary spaces can be challenging compared to the continuous setting \citep{eikema_approximate_2022, Roy2019ConvergenceDF, Deonovic2017ConvergenceDF}, as most standard diagnostics do not transfer naturally to discrete and specifically binary settings. For instance, popular convergence assessments such as effective sample size (ESS) \citep{ess} or $\hat{R}$ \citep{10.1214/ss/1177011136} compute variances and correlations of real-valued variables or vectors in multivariate generalisations \citep{Brooks01121998, Vats2018RevisitingTG, vats_multivariate_2019}. Often, they require a chosen real-valued summary/projection and can miss discrepancies in the joint distribution. In addition, they may not be intrinsically well-defined on discrete spaces endowed with combinatorial graph structures. This issue is exacerbated in binary spaces where the estimated covariance matrices may be singular. Further, these methods fundamentally assess agreement between chains rather than discrepancy from the target, and so cannot detect a bias shared by all chains. For example, ESS-based comparisons of different tempered-Gibbs samplers \citep{zanella_scalable_2019} are dominated by near-zero inclusion probabilities, thereby becoming undefined when a variable is never flipped. Consequently, there may be a need for many independent replications to produce stable low-variance estimates.

Prior work on evaluating samplers on discrete sequence spaces often assessed convergence using trace plots of low-dimensional summary statistics \citep{goshvadi_discs_2023, zanella_informed_2020}, providing limited quantitative insight into bias or sample quality. A few recent lines of work attempt to adapt classical diagnostics to non-Euclidean settings by embedding discrete states into the real line via a problem-relevant distance function. \citet{duttweiler2025traceplotthickensdevelopingallpurpose} develop a generalised traceplot based on proximal distance maps and then evaluate standard diagnostics on the mapped values. They note that applying their method can yield misleading results. %Specifically, a chain that correctly samples a majority of a single variable will appear to have extremely high autocorrelation and very low ESS, even when mixing is adequate. 
In the related setting of clustering, \citet{Asgharian} propose a single-chain convergence diagnostic tailored to discrete-space MCMC, constructing a Hotelling-type statistic on the highest-probability states by leveraging the unnormalised posterior. Typically, these techniques tend to compare relative frequencies among a few previously visited states. Further, these methods either ignore the target or use it only locally, and so cannot detect a bias shared by all chains or quantify how far the samples are from the posterior.

Coupling-based methods offer another multi-chain alternative. \citet{jacob_unbiased_2020} construct coupled Markov chains that meet in finite time, and \citet{biswas_estimating_2019} use these to obtain computable bounds on convergence, with the distribution of meeting times reflecting proximity to stationarity. However, for computationally intensive or slowly mixing chains where running multiple chains is costly, single-chain alternatives are especially appealing.

A popular metric for a set of discrete samples (or even continuous) from a single chain is the maximum mean discrepancy (MMD)~\citep{gretton_kernel_2012}. The MMD is computed against a set of reference samples \citep{grathwohl_oops_2021, zhang_langevin-like_2022} drawn from the target distribution.  However, the applicability is critically limited by the access to samples from the target distribution. This requirement is problematic when the quality or convergence to an unnormalised target is under investigation; precisely the setting we are concerned with. 

These limitations motivate discrepancy measures that compare an empirical distribution directly against the unnormalised target distribution. Stein discrepancies provide a mathematically principled measure of sample quality with respect to a target distribution \citep{anastasiou_steins_2021, gorham_measuring_2015}, and have been widely used to tune and assess MCMC output \citep{nemeth_stochastic_2021, south_postprocessing_2022, riabiz_optimal_2022}.

\subsection{Discrete Stein Discrepancy}

\label{sec:Stein discp}

Recall that $Q = \frac{1}{n}\sum_{i=1}^{n} \delta_{\mathbf{x}^{(i)}}$ is a probability measure supported on $\mathcal{X}$ and $\pi$ is a target distribution. A discrepancy between $\pi$ and $Q$ may be defined via the integral probability metric \citep{muller_integral_1997},
\begin{equation}
d_{\mathcal{H}}(\pi,Q) = \sup_{h \in \mathcal{H}} \left| \mathbb{E}_{Q}[h(X)] - \mathbb{E}_{\pi}[h(X)] \right|,
\end{equation}
but this is typically intractable when expectations under $\pi$ are unavailable.

Stein’s method \citep{stein_bound_1972, anastasiou_steins_2021} addresses this by introducing an operator $\mathcal{A}$ acting on a function class $\mathcal{G}$ such that the following zero expectation property under $\pi$ is satisfied,
\begin{equation}
\mathbb{E}_{\pi}[(\mathcal{A}g)(X)] = 0 \quad \forall \, g \in \mathcal{G}.
\end{equation}
This yields the Stein discrepancy \citep{gorham_measuring_2015},
\begin{equation}
\label{eqn:stein_discp}
\mathcal{S}(\pi , Q) = \sup_{g \in \mathcal{G}} \left| \mathbb{E}_{Q}[(\mathcal{A}g)(X)] \right|.
\end{equation}

Restricting $\mathcal{G}$ to the unit ball of a reproducing kernel Hilbert space (RKHS) \citep{berlinet_reproducing_2004}, induced by a positive-definite kernel $k$, yields the kernel Stein discrepancy (KSD) \citep{liu_kernelized_2016,gorham_measuring_2020}. Next, we define two desirable properties of Stein discrepancies following \citet{hodgkinson_reproducing_2021}. 

\begin{definition}[Separating]
\label{def:separating}
A Stein discrepancy $\mathcal{S}(\pi, \cdot)$ is \emph{separating} if, for every distribution
$Q$ on $\mathcal{X}$,
\[
\mathcal{S}(\pi,Q)=0 \quad\text{if and only if}\quad Q=\pi .
\]
\end{definition}

\begin{definition}[Convergence determining]
\label{def:conv_determining}
A Stein discrepancy $\mathcal{S}(\pi,\cdot)$ is \emph{convergence determining} if, for every
sequence of distributions $(Q_n)_{n\ge1}$ on $\mathcal{X}$,
\[
\mathcal{S}(\pi,Q_n)\to 0 \quad\text{implies}\quad Q_n \xrightarrow{\mathcal{D}} \pi .
\]
On the finite space $\mathcal{X}$, convergence in distribution is equivalent to
$Q_n(\mathbf{x})\to\pi(\mathbf{x})$ for every $\mathbf{x}\in\mathcal{X}$, and hence to
$\|Q_n-\pi\|_{\mathrm{TV}}\to0$.
\end{definition}

The generator of overdamped Langevin diffusion is a natural choice for a Stein operator in continuous spaces \citep{anastasiou_steins_2021,Gorham2019}, since the operator depends on the target only through the gradient of the log target. In the case where the space $\mathcal{X}$ is discrete, alternative Stein operators and kernel constructions are required to respect the underlying combinatorial structure. The seminal approach in this direction is the discrete kernel Stein discrepancy (DKSD) of \citet{yang_goodness--fit_2018}, which replaces the gradient in the Langevin--Stein operator with its discrete equivalent (see Appendix~\ref{app:DKSD}). \citet{shi_gradient_2022} discuss the utility of various discrete Stein operators for the purpose of improving gradient estimation in variational models. Analogous to continuous Stein operators, discrete Stein operators can be defined by identifying the generator \citep{Barbour1990, anastasiou_steins_2021} of a discrete-state Markov process. For example, the Zanella--Stein operator \citep{hodgkinson_reproducing_2021, shi_gradient_2022} can be viewed as the generator of the Zanella process discussed in Section~\ref{sec: Samplers}. This formulation enables the design of flexible kernelised Stein discrepancies based on local neighbourhoods and has been successfully applied to complex settings, such as comparing latent variable models \citep{kanagawa_kernel_2023} and sequential data \citep{baum_kernel_2023, amin_kernelized_2023} with variable dimensions. We refer to these constructions as the Zanella kernel Stein discrepancy (ZKSD).

While DKSD and ZKSD, with standard balancing functions and kernel choices, are broadly applicable and can be constructed to have the aforementioned desirable properties (Definition~\ref{def:separating} and Definition~\ref{def:conv_determining}), they can suffer from exploding variance and numerical instability due to their reliance on probability ratios that may become arbitrarily large \citep{kanagawa_kernel_2023, matsubara_generalized_2024}. This can occur when the support of the model is severely mismatched to that of the data. The Barker--Stein operator \citep{shi_gradient_2022}, a specific variant of the Zanella--Stein operator, addresses these limitations by choosing the Barker function ($g(t)=t/(1+t)$, see Section~\ref{sec: Samplers}) as a balancing function, which remains bounded however large the probability ratios become. However, a key challenge for ZKSD is the critical choice of neighbourhood, which requires non-trivial constructions for different discrete structures. The effect of kernels and their tuning parameters on the ZKSD are also not well understood.

A different line of work circumvents discrete-specific challenges by embedding discrete distributions into continuous spaces \citep{han_stein_2020}, typically via a base distribution such as a Gaussian with partitioned support. This allows the use of standard continuous Stein methods, but introduces approximation issues since the induced densities are not smooth and require specifying differentiable surrogate functions. Further, these methods may fail to capture the underlying discrete structures by missing graph-like dependencies between neighbouring states.

Beyond kernel discrepancies, alternative divergence-based formulations have also been developed \citep{matsubara_generalized_2024,eikema_approximate_2022}. The discrete Fisher divergence provides a score-matching perspective that can yield greater statistical efficiency than DKSD and has been applied to generalised Bayesian inference by \citet{matsubara_generalized_2024}. However, these methods have not been explicitly developed as a measure of sample quality in binary spaces where they may require alternate constructions to handle structural issues. In particular, similar to DKSD, the discrete Fisher divergence can suffer from exploding ratios in the case of mismatched or misspecified data. We instead use the Stein operator from the generator of the Glauber dynamics, which depends on $\pi$ only through the full conditionals $\pi(x_i \mid \mathbf{x}_{-i})$. Since these conditionals are probabilities, and hence bounded, the resulting discrepancy avoids the exploding probability ratios of DKSD and the discrete Fisher divergence. Further, it requires no neighbourhood choice beyond single-coordinate flips.

\section{Methodology}
We now introduce the GSD, associated theory and a fast approximation.

\label{sec:method_gibbs} 

\subsection{Gibbs--Stein Operator}
\label{subsec:Operator}

%Suppose for all $i=1,\dots,d$, a family of conditional inclusion probabilities $p_i(\mathbf{x}_{-i}) \in (0,1)$ are provided.
Applying the Glauber transition kernel from \eqref{eqn:glauber-kernel} to an arbitrary function $h:\mathcal{X}\rightarrow \mathbb{R}$ gives
% \begin{equation}
% \label{eqn:glauber}
% (Ph)(\mathbf{x}) = \frac{1}{d}\sum_{i=1}^d
% \Bigl\{ p_i (\mathbf{x}_{-i})\, h(\mathbf{x}_{1,-i}) + \bigl(1-p_i(\mathbf{x}_{-i})\bigr)\, h(\mathbf{x}_{-1,-i}) \Bigr\}.
% \end{equation}
\begin{align}
\label{eqn:glauber}
(Ph)(\mathbf{x})
&= \mathbb{E}\bigl[h(\mathbf{X}^{(t+1)}) \mid \mathbf{X}^{(t)} = \mathbf{x}\bigr] \\
&= \frac{1}{d}\sum_{i=1}^d
\left\{
\pi(x_i \mid \mathbf{x}_{-i})\, h(\mathbf{x})
+
\bigl(1-\pi(x_i \mid \mathbf{x}_{-i})\bigr)\, h(\mathbf{x}_{-x_i,-i})
\right\}\\
&= \frac{1}{d}\sum_{i=1}^d
\Bigl\{ \pi (x_i = 1 \mid \mathbf{x}_{-i})\, h(\mathbf{x}_{1,-i}) + \bigl(1-\pi(x_i = 1 \mid \mathbf{x}_{-i})\bigr)\, h(\mathbf{x}_{-1,-i}) \Bigr\}.
\end{align}
We identify that $\pi$ is the unique stationary distribution of the Glauber dynamics through the following assumptions.% \citep{besag_spatial_1974, arnold_compatible_1989}.

% \begin{assumption}[Compatibility and positivity]
% \label{ass:compat}
% There exists a distribution $\pi$ on $\mathcal{X}$ with $\pi(\mathbf{x})>0$ for all
% $\mathbf{x}\in\mathcal{X}$ such that $\pi(x_i = 1 \mid \mathbf{x}_{-i}) = p_i(\mathbf{x}_{-i})$
% for all $i$ and $\mathbf{x}$.
% \end{assumption}

\begin{assumption}[Connected support]
\label{ass:connected}
The support in $\pi$ is connected through single coordinate changes. Formally, in the set of states with positive support, $\text{supp}(\pi) = \{\mathbf{x}\in\mathcal{X} : \pi(\mathbf{x}) > 0\}$, any two states in $\text{supp}(\pi)$ are connected through a path in $\text{supp}(\pi)$ with consecutive states that differ in only one coordinate.
\end{assumption}

\begin{assumption}[Well-defined conditionals]
\label{ass:welldefined}
For all $i \in [d]$, $\pi(\mathbf{x}) + \pi(\mathbf{x}_{-x_i,-i}) > 0$ for all $\mathbf{x}\in\mathcal{X}$.
\end{assumption}

%Compatibility only rules out conditionals specified separately without a common joint distribution, for example, when the exact conditional distributions are unavailable and we rely on surrogate distributions that are not consistent with a single joint distribution. Positivity rules out hard constraints on the target, where $\pi(\mathbf{x}) = 0$ for some $\mathbf{x}$. Such situations may arise with variable selection priors that cap the number of active covariates or fix certain variables deterministically. However, for the Ising model and Bayesian variable selection problems considered in this paper, Assumption~\ref{ass:compat} holds.

\begin{lemma}
    \label{lem:unique}
    Under Assumptions~\ref{ass:connected}--\ref{ass:welldefined}, $\pi$ is the unique stationary distribution associated with the Glauber dynamics and the Markov chain is uniformly (geometrically) ergodic.% and $\mathbb{E}_\pi[\mathcal{A}h]=0$ holds for all $h$.
%     \begin{enumerate}
%   \item[(i)] $P$ is irreducible and aperiodic on $\mathcal{X}$;
%   \item[(ii)] $P$ is $\pi$-reversible, and $\pi$ is its unique stationary distribution;
%   \item[(iii)]  the Stein identity $\mathbb{E}_\pi[\mathcal{A}h]=0$ holds for $\mathcal{A}=P-I$ and all $h$.
% \end{enumerate}
\end{lemma}
The proof is provided in Appendix \ref{app:proof_unique}. Assumptions~\ref{ass:connected}--\ref{ass:welldefined} are mild assumptions met by most Ising models and Bayesian variable selection models. An example of when they do not hold is in Bayesian variable selection models where the prior specifies the exact number of variables that must be turned on, or when two variables are deterministically linked to be always on or off together.

The generators of discrete-time Markov processes, or equivalently the associated Stein operators, are $\mathcal{A}=P-I$. While this formulation of the operator can be used for any general discrete-time Markov process, the computation may not be tractable for any general Markov transition kernel $P$, even in the finite domain. Fortunately, the generator of Glauber dynamics \citep{reinert_approximating_2019,bresler_steins_2019,xu_stein_2021,shi_gradient_2022} depends solely on the full conditional distributions of $\pi$ and can be evaluated without the normalising constant. We have that $\mathbb{E}_\pi[\mathcal{A}h]=0$ for all $h$ since the operator $P$ is $\pi$-invariant (Lemma \ref{lem:unique}).

% Let $P$ be a reversible and irreducible Markov kernel associated with the Glauber dynamics of Section~\ref{sec:Glauber}. For an arbitrary function $h:\mathcal{X}\to\mathbb{R}$,

% \begin{align}
% \label{eqn:One step}
% (Ph)(\mathbf{x})
% &= \mathbb{E}\bigl[h(\mathbf{X}^{(t+1)}) \mid \mathbf{X}^{(t)} = \mathbf{x}\bigr] \\
% &= \frac{1}{d}\sum_{i=1}^d
% \left\{
% \pi(x_i \mid \mathbf{x}_{-i})\, h(\mathbf{x})
% +
% \bigl(1-\pi(x_i \mid \mathbf{x}_{-i})\bigr)\, h(\mathbf{x}_{i-1,-i})
% \right\}.
% \end{align}

The Gibbs--Stein operator also appears in \citet{dellaportas2012control} and \citet{shi_gradient_2022}, where it is used to construct control variates for variance reduction rather than to assess sample quality. 
%\citet{shi_gradient_2022} utilise the Gibbs--Stein operator for variance reduction in the context of variational inference.
More generally, \citet{hodgkinson_reproducing_2021} analyse Stein operators based on the locally balanced proposals of \citet{zanella_informed_2020}, which are also used by \citet{baum_kernel_2023}. Lemma \ref{lem:barker} shows that, in the binary setting, the Gibbs--Stein discrepancy is a special case of this class, up to a normalising constant. Lemma~\ref{lem:barker} makes precise an observation of \citet[Section~6.3]{shi_gradient_2022}, who note that the Gibbs and Barker operators are very similar for binary variables, and who recommend the Gibbs operator for binary components because it is numerically stable \citep[Section~3.1]{shi_gradient_2022}. 

\begin{lemma}[Glauber dynamics as a locally balanced process]
\label{lem:barker}
%Under Assumption~\ref{ass:compat}, 

For the product binary space $\mathcal{X}$, the Gibbs--Stein operator is equivalent up to normalisation constant to the Zanella--Stein operator (Equation~ \ref{eq:Zanella operator}) with Barker balancing function $g(t)=t/(1+t)$. In particular, the Glauber generator
$\mathcal{A}=P-I$ satisfies
\[
(\mathcal{A}f)(\mathbf{x})=\frac1d\sum_{\mathbf{y}\in \partial\mathbf{x}}
g\!\left(\frac{\pi(\mathbf{y})}{\pi(\mathbf{x})}\right)\{f(\mathbf{y})-f(\mathbf{x})\},
\]
for all $f:\mathcal{X}\to\mathbb{R}$, where $\partial\mathbf{x}=\{\mathbf{x}_{-x_i,-i}: i\in[d]\}$ is the single-flip neighbourhood. 
\end{lemma}

% \textcolor{red}{An equivalent perspective is through the Poisson equation $Ph - h = \mathbb{E}_{\pi}f - f,$ where \(f:\mathcal X\to\mathbb R\) is a given test function and \(h\) denotes the corresponding solution. Since \(\pi\) is stationary for \(P\), \(\mathbb{E}_{\pi}(h-Ph)=0\), so the Stein equation corresponding to the discrepancy \eqref{eqn:gibbs-discp} can be viewed as the Poisson equation corresponding to the operator $P$ \citep{south_control_2024}.}

\subsection{Kernelised Gibbs--Stein Discrepancy}
\label{sec:kernelized_gibbs}

A computable Stein discrepancy can be obtained by constructing an RKHS following the earlier approaches of \citet{gorham_measuring_2020} and \citet{oates_control_2017}. We define reproducing Stein kernels \citep{hodgkinson_reproducing_2021} to perform the optimisation required in \eqref{eqn:stein_discp}. Specifically, the assumptions of Proposition~1 of \citet{hodgkinson_reproducing_2021} simplify considerably on the finite state space $\mathcal{X}=\{-1,1\}^d$. The construction requires no additional regularity conditions beyond Assumptions~\ref{ass:connected}--\ref{ass:welldefined}.

Suppose $k:\mathcal{X}\times\mathcal{X}\to\mathbb{R}$ is a given positive-definite kernel with RKHS $\mathcal{H}_k$. The Gibbs--Stein kernel, corresponding to the Stein operator (see Section~\ref{subsec:Operator}), $\mathcal{A} h(x)= P h(x) - h(x) $, acting on real-valued functions $h$ is
\begin{equation}
k_G(\mathbf{x},\mathbf{y})
=\mathcal{A}_{\mathbf{x}}\mathcal{A}_{\mathbf{y}}
k(\mathbf{x},\mathbf{y}).
\label{eqn:gibbs_kernel}
\end{equation}

Here the subscript denotes application of the operator to the kernel coordinate. Performing the optimisation over the RKHS $\mathcal{H}_k$ as in equation~\eqref{eqn:stein_discp} (see Appendix~\ref{app:stein_optim}) yields the following closed form Stein discrepancy,
\begin{align}
\label{eqn:S2}
\mathcal{S}(\pi,Q)^2 &= \mathbb{E}_{\mathbf{X},\mathbf{X}'\sim Q}\big[k_G(\mathbf{X},\mathbf{X}')\big]\\
&= \frac{1}{n^2}\sum_{i=1}^n\sum_{j=1}^n k_G\big(\mathbf{x}^{(i)},\mathbf{x}^{(j)}\big).
\end{align}
Expanding $k_G$ gives
\begin{equation}
\label{eqn:kG}
k_G(\mathbf{x},\mathbf{y}) = k(\mathbf{x},\mathbf{y}) - P_{\mathbf{x}}k(\mathbf{x},\mathbf{y})
- P_{\mathbf{y}}k(\mathbf{x},\mathbf{y}) + P_{\mathbf{x}}P_{\mathbf{y}}k(\mathbf{x},\mathbf{y}),
\end{equation}
where $P_{\mathbf{x}}$ and $P_{\mathbf{y}}$ denote $P$ acting on the first and second argument of $k$, respectively. Substituting the Glauber kernel \eqref{eqn:glauber-kernel} into each term of \eqref{eqn:kG} gives a simplified closed-form expression. See Appendix~\ref{app:GKSD-eq} for the full expressions.

Every term in \eqref{eqn:kG} depends on $\pi$ only through the full conditionals $\pi(x_i\mid\mathbf{x}_{-i})$. For binary targets, $\pi(x_i\mid\mathbf{x}_{-i}) = \pi(\mathbf{x})/\{\pi(\mathbf{x}) + \pi(\mathbf{x}_{-x_i,-i})\}$, so these terms are determined by the single-flip ratios $\pi(\mathbf{x}_{-x_i,-i})/\pi(\mathbf{x})$. A plain Gibbs sampler only evaluates the full conditional of the coordinate being updated, so the remaining conditionals must be computed separately. In contrast, locally balanced and tempered Gibbs samplers (Section~\ref{sec: Samplers}) typically evaluate all single-flip ratios at each iteration to construct their proposals or importance weights; thereby, the full conditional probabilities are usually available at no additional cost.

Computational convenience alone does not provide a useful diagnostic; it must also detect when a sample fails to approximate $\pi$. The following result shows that the Gibbs--Stein discrepancy is separating and convergence determining under a simple condition on the kernel.

\begin{proposition}
\label{prop:gksd_convergence}
Suppose Assumptions~\ref{ass:connected}--\ref{ass:welldefined} hold and $k$ is $C_0$-universal on $\mathcal{X}$
(equivalently, the Gram matrix $K = [k(\mathbf{x},\mathbf{y})]_{\mathbf{x},\mathbf{y}\in\mathcal{X}}$ is strictly positive definite). Then $\mathcal{S}(\pi, \cdot)$ is separating (Definition~\ref{def:separating}) and convergence determining (Definition~\ref{def:conv_determining}).
\end{proposition}

Proposition~\ref{prop:gksd_convergence} is the finite-state analogue of Propositions~3 and~4 of \citet{hodgkinson_reproducing_2021}, who show that a reproducing Stein kernel built from the generator of an exponentially ergodic Markov process and a $C_0$-universal base kernel yields a separating discrepancy, which is moreover convergence determining whenever tightness can be guaranteed. On $\mathcal{X}$ these requirements are immediate. Lemma~\ref{lem:unique} gives uniform ergodicity, which implies exponential ergodicity \citep{levin_markov_2017}. Since $\mathcal{X}$ is finite, $C_0(\mathcal{X})=\mathbb{R}^{\mathcal{X}}$, so $k$ is $C_0$-universal if and only if it is strictly positive definite on $\mathcal{X}$, and tightness is automatic. See Appendix~\ref{app:gksd_convergence_proof} for the full proof. The polynomial kernel \eqref{eqn:k_r} is strictly positive definite only for $r=d$, and the exponential Hamming kernel (Subsection~\ref{ssec:hamming}) is strictly positive definite.

%\begin{example}[Polynomial kernel]
%\label{ex:poly_kernel}
\subsection{Polynomial GSD}
\label{ssec:poly_kernel}
% Let
% \[
% k_1(\mathbf{x},\mathbf{y})=\mathbf{x}^\top \mathbf{y}, \qquad k_2(\mathbf{x},\mathbf{y}) = (\mathbf{x}^\top \mathbf{y})^2.
% \]
% These kernels admit the finite-dimensional feature maps
% \[
% \phi_1(\mathbf{x})=\bigl(\{x_i\}_{i=1}^d\bigr), \qquad \phi_2(\mathbf{x})=\bigl(\{x_i\}_{i=1}^d,\;\{x_ix_j\}_{1\le i\le j\le d}\bigr),
% \]
% respectively, thereby lending the factorizable computation of the kernel as
% $k_i(\mathbf{x},\mathbf{y})=\langle \phi_i(\mathbf{x}),\phi_i(\mathbf{y})\rangle$ for $i =1,2$. This allows the calculation of the discrepancy such that the computational complexity scales linearly in the number of samples ($\mathcal{O}(n)$). See appendix \ref{app:Poly_kernel_eq} for the associated linear-time computable discrepancies

For polynomial order $r \in [d]$, define pure $r$-th order and general $r$-th order Walsh polynomial kernels to be, respectively,
\begin{align}
     k_{=r}(\mathbf{x},\mathbf{y}) &= \frac{1}{\binom{d}{r}}\sum_{S\subseteq [d]: \,  |S|= r} W_S(\mathbf{x})W_S(\mathbf{y}) \label{eqn:k_ronly}\\
     k_{\leq r}(\mathbf{x},\mathbf{y}) &= \sum_{S\subseteq [d]: \,  |S|\leq r} \omega_{|S|} W_S(\mathbf{x})W_S(\mathbf{y}) \label{eqn:k_r},
\end{align}
where $\omega_{|S|}>0$ is the weight for each monomial of order $|S|$. This weight is used for connections with the exponential Hamming kernel in Section \ref{ssec:hamming}, but for the polynomial GSD itself we use $\omega_{|S|} = 1$. Polynomial kernels have previously been used for the KSD on continuous spaces, where they assess moment convergence for Gaussian targets \citep{Srinivasan2025}.%Since the corresponding RKHS is finite-dimensional, this kernel is not characteristic. % - removed, since it'll always be finite-dimensional for discrete spaces, it's just equal to the size of the state space
%\end{example}
%In the numerical experiments in Section \ref{sec:exp}, we use $\omega_{|S|}=1$ for the orders being considered.

\begin{proposition}[Polynomial kernels]
\label{prop:poly}
The polynomial GSD is 
   \begin{align*}
    \mathcal{S}_{k_{\leq r}}(\pi,Q)^2 &= \sum_{S\subseteq [d]: \,  |S|\leq r} \omega_{|S|}\left(\mathbb{E}_Q[(\mathcal{A} W_S)(\mathbf{X})] \right)^2,%\\
   %
   %&= \sqrt{\sum_{S\subseteq [d]: \,  |S|\leq r} \omega_{|S|}\left(\frac{1}{d} \sum_{i \in S}    \mathbb{E}_{x\sim Q}[W_{S\setminus\{i\}}(x)m_i(x_{-i})] - \mathbb{E}_{x\sim Q}[W_S(x)]\right)^2}
   \end{align*}
where
   \begin{align*}
       \mathcal{A} W_S(\mathbf{x}) &= \frac{1}{d} \sum_{i \in S}    \left\{\mathbb{E}_{\pi}[W_S(\mathbf{X}) |\mathbf{X}_{-i}=\mathbf{x}_{-i}] - W_S(\mathbf{x})\right\}\\
       &= \frac{1}{d} \sum_{i \in S}    \left\{W_{S\setminus\{i\}}(\mathbf{x})\mathbb{E}_{\pi}[X_i |\mathbf{X}_{-i}=\mathbf{x}_{-i}] - W_S(\mathbf{x})\right\}.
   \end{align*}
   %and $m_i(x_{-i})=\mathbb{E}_{\pi}[\mathbf{X}_i |\mathbf{X}_{-i}=\mathbf{x}_{-i}]$.
% \begin{align*}
%    \mathbb{E}_Q[(\mathcal{A} W_S)(x)] &= \frac{1}{d} \sum_{i \in S}    \mathbb{E}_{Q}[W_{S\setminus\{i\}}(x)m_i(x_{-i})] - \mathbb{E}_{Q}[W_S(x)].
% \end{align*}
For product Bernoulli $\pi$, $ \mathcal{S}_{k_{\leq r}}(\pi,Q)=0$ if and only if all (mixed) moments up to order $r$ of $\pi$ and $Q$ match (equivalently, $\mathbb{E}_Q[W_S(\mathbf{X})] = \mathbb{E}_{\pi}[W_S(\mathbf{X})]$ for all $|S| \leq r$). For the uniform distribution on the hypercube, $ \mathcal{S}_{k_{\leq r}}(\pi,Q)$ is a weighted Euclidean distance between non-central (mixed) moments.%, specifically
% \begin{align*}
%      \mathcal{S}_{k_{\leq r}}(\pi,Q)^2 &= \sum_{S\subseteq [d]: \,  |S|\leq r} \frac{ \omega_{|S|}|S|^2}{d^2} \left(\mathbb{E}_Q[W_S(x)] - \mathbb{E}_{\pi}[W_S(x)]\right)^2.
% \end{align*}
\end{proposition}
The proof is provided in Appendix \ref{app:proof_poly}. We note that moments of order $r=1$ are marginal means, making them of interest for Bayesian variable selection problems where one is often interested in marginal inclusion probabilities. Moments of order $r=2$ are pairwise interactions. Regardless of the form for $\pi$, using $r=d$ means that all possible discrepancies between $Q$ and $\pi$ can theoretically be detected, but computation using $r=d$ is infeasible in high dimensions. Using the form for $\mathcal{A}W_S(\mathbf{x})$ in Proposition~\ref{prop:poly}, one can also see that $\mathcal{S}_{k_{\leq r}}(\pi,Q)$ is a weighted Euclidean distance between Monte Carlo and Rao--Blackwellised estimates of mixed moments.

\subsection{Exponential Hamming GSD}
\label{ssec:hamming}
%\begin{example}[Exponential Hamming kernel]
%\label{ex:hamming}
For $\lambda_0>0$, define the exponential Hamming kernel
\[
k_{\lambda_0}(\mathbf{x},\mathbf{y})=\exp\!\left(-\lambda_0\,d_H(\mathbf{x},\mathbf{y})\right),
\]
where $d_H(\mathbf{x},\mathbf{y})=\frac{1}{2}\sum_{i=1}^d |x_i-y_i|$, or equivalently $d_H(\mathbf{x},\mathbf{y}) = \sum_{j=1}^d \mathbbm{1}(x_j \neq y_j)$, is the Hamming distance. 
% \textcolor{red}{Since
% \[
% k_{\lambda_0}(\mathbf{x},\mathbf{y})=\prod_{i=1}^d \kappa_{\lambda_0}(x_i,y_i),\qquad
% \kappa_{\lambda_0}(a,b)=
% \begin{cases}
% 1, & a=b,\\
% e^{-\lambda_0}, & a\neq b,
% \end{cases}
% \]
% the kernel factorizes coordinatewise, making the evaluation of the Gibbs--Stein kernel particularly efficient.}
%\end{example}

\begin{proposition}[Walsh decomposition]
\label{prop:Walsh}
Using a spectral decomposition, the GSD using an exponential Hamming kernel can be reformulated as
\begin{align}
     \mathcal{S}_{k_{\lambda_0}}(\pi,Q)^2 &= \sum_{S \subseteq [d]} (1-b)^{d-|S|} b^{|S|} \left(\mathbb{E}_Q[(\mathcal{A} W_S)(\mathbf{X})]\right)^2 \label{eqn:WalshBinom}\\
    %&= \sum_{r=0}^d w_r A_r(\pi,Q)\\
    %&= \mathbb{E}_{r \sim \text{Binomial}(d,b)}[A_r(\pi,Q)],
%\end{align}
%where $w_r = \binom{d}{r}a^{d-r}b^r$. Furthermore, $ \mathcal{S}_{k_{=r}}(\pi,Q)^2=A_r(\pi,Q)$ so
%\begin{align}
    % \mathcal{S}_{k_{\lambda_0}}(\pi,Q)^2 &= \sum_{r=0}^d w_r  \mathcal{S}_{k_{=r}}(\pi,Q)^2\\
    &= \mathbb{E}_{r \sim \mathrm{Binomial}(d,b)}[ \mathcal{S}_{k_{=r}}(\pi,Q)^2], \label{eqn:WalshBinom2}
\end{align} 
where $b=\frac{1-\exp(-\lambda_0)}{2}$.
%For the Gibbs Stein discrepancy,
% \begin{align*}
%    \mathbb{E}_Q[(\mathcal{A} W_S)(X)]&= \frac{1}{d} \sum_{i \in S}    \mathbb{E}_{Q}[W_{S\setminus\{i\}}(x)m_i(x_{-i})] - \mathbb{E}_{Q}[W_S(x)].
%    %
% \end{align*}
%and $A_0(\pi,Q) = \Delta_{\emptyset}(\pi,Q)^2 = 0$.
\end{proposition}
The proof is provided in Appendix \ref{app:proof_walsh}, and it also applies for other Stein operators $\mathcal{A}$ and their associated Stein discrepancies using the exponential Hamming kernel on binary spaces. This kernel has previously been used for KSD on discrete spaces \citep{baum_kernel_2023, matsubara_generalized_2024}, but, to our knowledge, no theory for its use in KSD exists to date.

%This proposition reveals that GSD with an exponential Hamming kernel is a weighted sum of GSD applied to monomial terms and it reveals a clear relationship with the polynomial GSD from Section \ref{ssec:poly_kernel}.
This proposition, combined with Proposition \ref{prop:poly}, provides useful information about which discrepancies the GSD with exponential Hamming kernel is likely able to detect well. For the uniform distribution on the hypercube, GSD with exponential Hamming kernel is a weighted Euclidean distance between (mixed) moments, where the weight for $(\mathbb{E}_Q[W_S(\mathbf{X})] - \mathbb{E}_{\pi}[W_S(\mathbf{X})])^2$ is $\omega_{|S|}|S|^2d^{-2} = (1-b)^{d-|S|} b^{|S|}|S|^2 d^{-2}$. All moments of the same order have equal weight, and the total weight for order $|S|=r$ is $\binom{d}{r}(1-b)^{d-r} b^{r}r^2 d^{-2}$. There are $\binom{d}{r}$ moments of order $r$, so discrepancies spread across multiple (mixed, non-central) moments are easier to detect than those affecting only a single high-order moment.

Proposition \ref{prop:Walsh} also guides practical application of the discrepancy. Following \eqref{eqn:WalshBinom2}, for a fixed $\lambda_0$, the expected order of the polynomial GSD increases linearly with $d$. To tune $\lambda_0$ to achieve a desired expected order of $\mathbb{E}[r]=\bar{r}<\frac{d}{2}$, one should select $\lambda_0 = -\log(1-\frac{2\bar{r}}{d})$. We use $\bar{r}=2$ in the empirical studies of Section \ref{sec:exp}. Finally, the proposition provides a natural route to random feature approximations of the exponential Hamming GSD, which we introduce in Section \ref{ssec:RFGSD}.

% \begin{example}[Tanimoto kernel] \textcolor{blue}{Can we remove this so we don't get asked why we didn't implement it and we don't need to find a place for it?}
% The Tanimoto (or Jaccard) kernel is naturally defined for indicator (set-membership) vectors in
% $\{0,1\}^d$. To apply it on $\mathcal{X}=\{-1,+1\}^d$, we recode each coordinate via
% $u_i = (x_i+1)/2 \in \{0,1\}$, writing $\mathbf{u} = (\mathbf{x}+\mathbf{1})/2$ (and similarly
% $\mathbf{v}$ for $\mathbf{y}$), and define
% \[
% k(\mathbf{x},\mathbf{y})=
% \frac{\mathbf{u}^\top \mathbf{v}}
% {\|\mathbf{u}\|_1+\|\mathbf{v}\|_1-\mathbf{u}^\top \mathbf{v}},
% \]
% where $\|\mathbf{u}\|_1=\sum_{i=1}^d u_i$ is the number of coordinates of $\mathbf{x}$ equal to $+1$.
% This kernel measures similarity through the ratio of the
% intersection to the union of the corresponding binary sets. Unlike the Hamming kernel, it does not
% factorize over coordinates, so the Gibbs--Stein kernel is evaluated by directly computing the
% required flipped kernel values.
% \end{example}

\subsection{Random Feature Approximation} \label{ssec:RFGSD}

% \textcolor{blue}{This seems a little over-complicated to me (Leah), especially with the features not being written as Walsh polynomials, and the beginning part is repeating content that was in the theory I provided earlier and that's now in the paper. I suggest a simplified version starting out like how I started the duplicated section (coming up next). The importance sampling version is also more complicated than we need and it's not clear what you're using for the importance distribution from a quick look of the text.}
% \textcolor{blue}{Consider shifting content here, and then providing some brief intuition on when it might be separating - e.g. if the discrepancy is in a single high-order (mixed) moment then it has a high probability of missing it, whereas if it affects several (mixed) moments then there's a higher chance that the relevant features are selected.}

Proposition~\ref{prop:Walsh} showed that
\begin{align*}
    \mathcal{S}_{k_{\lambda_0}}(\pi,Q)^2 &= \mathbb{E}_{\mathbf{x},\mathbf{y} \sim Q}[\mathcal{A}_{\mathbf{x}}\mathcal{A}_{\mathbf{y}}k_{\lambda_0}(\mathbf{x},\mathbf{y})]\\
    &= \sum_{S \subseteq [d]} \omega_S \left(\mathbb{E}_Q[(\mathcal{A} W_S)(\mathbf{X})]\right)^2, \qquad \omega_S = (1-b)^{d-|S|} b^{|S|}.
\end{align*}
While mathematically equivalent, the complexities of these two operations are $\mathcal{O}(n^2d)$ and $\mathcal{O}(nd2^d)$, respectively, where the former uses the fact that flipping a single coordinate multiplies $k_{\lambda_0}$ by $e^{\pm\lambda_0}$, so the double sum over coordinates in \eqref{eqn:gibbs_kernel} factorises and each kernel evaluation costs $\mathcal{O}(d)$. Fortunately, the representation in \eqref{eqn:WalshBinom} provides a natural way to obtain random feature approximations.

We propose to approximate the exponential Hamming GSD using the spectral decomposition in Proposition \ref{prop:Walsh}, using the concept of random feature Stein discrepancies \citep{huggins}. For $\{S_{\ell}\}_{\ell=1}^M  \sim \nu$ for a number $M \in \mathbb{N}_{>0}$ of random features and importance distribution $\nu$, the random-feature exponential Hamming GSD is
\begin{equation}
\label{eqn:RF-GKSD}
\mathrm{RF\text{-}GSD}(\pi,Q)^2
%= \Big( \frac{1}{m}\sum_{\ell=1}^m \frac{\omega_{S_\ell}^{q/2}\binom{d}{r_\ell}}{\nu(r_\ell)}\,
%\big|\mathbb{E}_Q[(\mathcal{A}W_{S_\ell})(\mathbf{x})]\big|^q \Big)^{2/q}.
= \frac{1}{M}\sum_{\ell=1}^M \frac{(1-b)^{d-|S_{\ell}|} b^{|S_{\ell}|}}{\nu(S_\ell)}\,
\big(\mathbb{E}_Q[(\mathcal{A}W_{S_\ell})(\mathbf{X})]\big)^2.
\end{equation}
% We use $\nu(S_{\ell}) = (1-b)^{d-|S_{\ell}|} b^{|S_{\ell}|}$, which draws each coordinate $j \in [d]$ in $S_\ell$ independently with probability $b$ or equivalently draws $r_1,\dots,r_m \sim \text{Binomial}(r,d)$ and then a subset $S_\ell$ is drawn uniformly from $\{S \subseteq [d] : |S| = r_\ell\}$. We have that $\mathrm{RF\text{-}GSD}^2_{q}(\pi,Q) = \frac{1}{m}\sum_{\ell=1}^m
% \big(\mathbb{E}_Q[(\mathcal{A}W_{S_\ell})(\mathbf{x})]\big)^2$. The resulting procedure is shown in Algorithm 1.
%The average inside the brackets is an unbiased estimate of $\sum_{S\subseteq[d]}\omega_S^{q/2}\big|\mathbb{E}_Q[(\mathcal{A}W_S)(\mathbf{x})]\big|^q$. For $q=2$, using $\omega_{S_\ell}\binom{d}{r_\ell}=w_{r_\ell}$, where $w_r = \binom{d}{r}(1-b)^{d-r}b^{r}$, the weight reduces to $w_{r_\ell}/\nu(r_\ell)$ and this is an unbiased estimate of $\mathcal{S}^2_{k_{\lambda_0}}(\pi,Q)$. Replacing $\mathbb{E}_Q$ with the average over samples $\mathbf{x}^{(1)},\dots,\mathbf{x}^{(n)}$ gives the non-negative estimator
% \[
% \widehat{\mathrm{RF\text{-}GSD}}^2_{2} = \frac{1}{m}\sum_{\ell=1}^m \frac{w_{r_\ell}}{\nu(r_\ell)}
% \Big(\frac{1}{n}\sum_{i=1}^n(\mathcal{A}W_{S_\ell})(\mathbf{x}^{(i)})\Big)^2 ,
% \]
% which requires $\mathcal{O}(nd)$ full-conditional evaluations and $\mathcal{O}(nm)$ evaluations of
% $\mathcal{A}W_{S}$.
Choosing $\nu(S_{\ell}) =  (1-b)^{d-|S_{\ell}|} b^{|S_{\ell}|}$ so that all importance weights equal one is equivalent to including each coordinate $j \in [d]$ in $S_\ell$ independently with probability $b$, or drawing $r_1,\dots,r_M \sim \text{Binomial}(d,b)$ and then drawing a subset $S_\ell$ uniformly from $\{S \subseteq [d] : |S| = r_\ell\}$. The discrepancy then takes the simpler form $\mathrm{RF\text{-}GSD}(\pi,Q)^2 = \frac{1}{M}\sum_{\ell=1}^M \big(\mathbb{E}_Q[(\mathcal{A}W_{S_\ell})(\mathbf{X})]\big)^2$. % this is the polynomial GSD of Proposition~\ref{prop:poly} restricted to the randomly selected monomials $W_{S_1},\dots,W_{S_M}$, each with weight $1/M$, and its expectation over the random features is the exponential Hamming GSD $\mathcal{S}^2_{k_{\lambda_0}}(\pi,Q) = \mathbb{E}_{r \sim \mathrm{Binomial}(d,b)}[\mathcal{S}^2_{k_{=r}}(\pi,Q)]$ from Proposition~\ref{prop:Walsh} and Theorem~\ref{thm:walsh}.
The resulting estimator is summarised in Algorithm~\ref{alg:rf-gksd}.

\begin{algorithm}[t]
\caption{A random feature Gibbs--Stein discrepancy}
\label{alg:rf-gksd}
\begin{algorithmic}[1]
\Require samples $\mathbf{x}^{(1)},\dots,\mathbf{x}^{(n)} \in \{-1,+1\}^d$; full conditionals
$\pi(x_j \mid \mathbf{x}_{-j})$; kernel parameter $\lambda_0 > 0$; number of features $M$
\State $b \gets (1-e^{-\lambda_0})/2$
\For{$\ell = 1,\dots,M$}
    \State $r_\ell \sim \mathrm{Binomial}(d,b)$
    \State $S_\ell \sim \mathrm{Unif}\{S \subseteq [d] : |S| = r_\ell\}$
    \State $T_\ell \gets \frac{1}{n}\sum_{i=1}^n (\mathcal{A}W_{S_\ell})(\mathbf{x}^{(i)})$
\EndFor
\State \Return $\widehat{\mathrm{RF\text{-}GSD}}^2 = \frac{1}{M}\sum_{\ell=1}^M T_\ell^2$
\end{algorithmic}
\end{algorithm}

% \begin{theorem}
% \label{prop:gksd_convergence}
% Suppose Assumption~\ref{ass:compat} holds and $k$ is $C_0$-universal on $\mathcal{X}$
% (equivalently, the Gram matrix $K$ is strictly positive definite). Then there exist constants
% $0<c\le C<\infty$, depending only on $\pi$, $P$ and $k$, such that for every distribution $\mu$ on
% $\mathcal{X}$,
% \[
% c\,\|\mu-\pi\|_{\mathrm{TV}} \;\le\; \mathcal{S}(\pi\|\mu) \;\le\; C\,\|\mu-\pi\|_{\mathrm{TV}} .
% \]
% Consequently $\mathcal{S}(\pi\|\cdot)$ is separating and convergence determining. In particular, this
% holds for the Hamming kernel of Example~\ref{ex:hamming} for every $\lambda_0>0$.
% \end{theorem}

% \begin{corollary}
% \label{cor:hamming_convergence}
% For the Hamming kernel $k(\mathbf{x},\mathbf{y})=e^{-\lambda_0 d_H(\mathbf{x},\mathbf{y})}$ of
% Example~\ref{ex:hamming} and every $\lambda_0>0$, $\mathcal{S}(\pi\|\cdot)$ is separating and convergence
% determining, with
% \[
% 2\,\gamma(P)\,\bigl(1-e^{-\lambda_0}\bigr)^{d/2}\sqrt{\pi_{\min}}\;\|\mu-\pi\|_{\mathrm{TV}}
% \;\le\;\mathcal{S}(\pi\|\mu)\;\le\;4\,\|\mu-\pi\|_{\mathrm{TV}} .
% \]
% \end{corollary}

\section{Experiments}

\label{sec:exp}

We assess the Gibbs--Stein discrepancies on targets whose state space is small enough to enumerate, so that each discrepancy can be checked against discrepancies like total variation distance. Section~\ref{sec:toy-ising} considers an Ising model, with samples generated by Glauber dynamics at a perturbed inverse temperature to give different levels of misspecification, and compares the Gibbs--Stein discrepancies with existing discrete Stein discrepancies. Section~\ref{sec:bvs-setup} considers Bayesian variable selection under three designs that vary the correlation between covariates, and examines whether the discrepancies can assess the quality of samples from the Gibbs sampler and the tempered Gibbs sampler. We write GKSD for the GSD with the exponential Hamming kernel and RF-GKSD for its random-feature approximation. Code to reproduce all experiments is available at \url{https://github.com/Nars98/Gibbs-Stein-Discrepancy}.

\subsection{Toy Ising Models}
\label{sec:toy-ising}

We generate samples from deliberately perturbed versions of the target, specifically by changing the inverse temperature parameter ($\beta$) in the Ising model and evaluate them
against the fixed target with $\beta=1$. As the perturbation grows, the samples move further from the target, and
a useful discrepancy should grow with it, in agreement with the exact TV distance. When there is no
perturbation, the discrepancy should be close to zero.

For small Ising systems, the full state space can be enumerated, so the normalising constant and
the exact target probability mass function (pmf) can be computed directly. This gives a
ground-truth benchmark against which the Stein discrepancies can be checked.

We consider a one-dimensional Ising chain on $\mathcal{X}$ with $d = 15$, so that
$|\mathcal{X}| = 2^{15}$. For inverse temperature $\beta$, let $\pi_\beta(\mathbf{x}) = \tilde\pi_\beta(\mathbf{x})/Z_\beta$, with

\begin{equation}
  \tilde\pi_\beta(\mathbf{x}) \;=\; \exp\!\Big\{\beta\Big(\sum_{i=1}^{d-1} \lambda_{i,i+1}\,x_i x_{i+1}
      + \sum_{i=1}^d \alpha_i x_i\Big)\Big\},
  \label{eqn:ising-target}
\end{equation}
which is Example~\ref{ex:ising} on a chain graph, where $\lambda_{i,i+1} = 0.5$ and $\alpha_i \overset{\text{iid}}{\sim} \mathrm{Unif}(-0.5, 0.5)$
held fixed. The target is $\pi_1$, that is, \eqref{eqn:ising-target} with $\beta = 1$. The single-site conditionals
$\pi_1(x_i \mid \mathbf{x}_{-i})$ required by Glauber dynamics follow directly from \eqref{eqn:ising-target}. The alternate discrepancies use $\tilde\pi_1$. The normalising constant $Z_1$ is computed by
enumeration and is used solely for the exact TV reference.

Samples are generated by Glauber dynamics, that is, random-scan Gibbs sampling, targeting $\pi_{1+\varepsilon}$, while the
diagnostics are always evaluated against the fixed target $\pi_1$. The three settings are:
\begin{itemize}
  \item $\varepsilon = 0$ (sampler at $\beta = 1$). This is the correctly specified case, in which
        the chain targets $\pi_1$.
  \item $\varepsilon = -1$ (sampler at $\beta = 0$). The sampler targets the uniform distribution
        on $\mathcal{X}$, with independent spins and no coupling or field.
  \item $\varepsilon = -3$ (sampler at $\beta = -2$). Both the couplings and the field are reversed
        in sign, which induces antiferromagnetic structure.
\end{itemize}
Each chain is run for $1{,}000$ burn-in iterations, and followed by $n = 10^4$ retained samples
$\mathbf{x}^{(1)},\dots,\mathbf{x}^{(n)}$.

\begin{figure}[H]
  \centering
  \begin{minipage}[c]{0.8\textwidth}
    \centering
    \includegraphics[width=\textwidth]{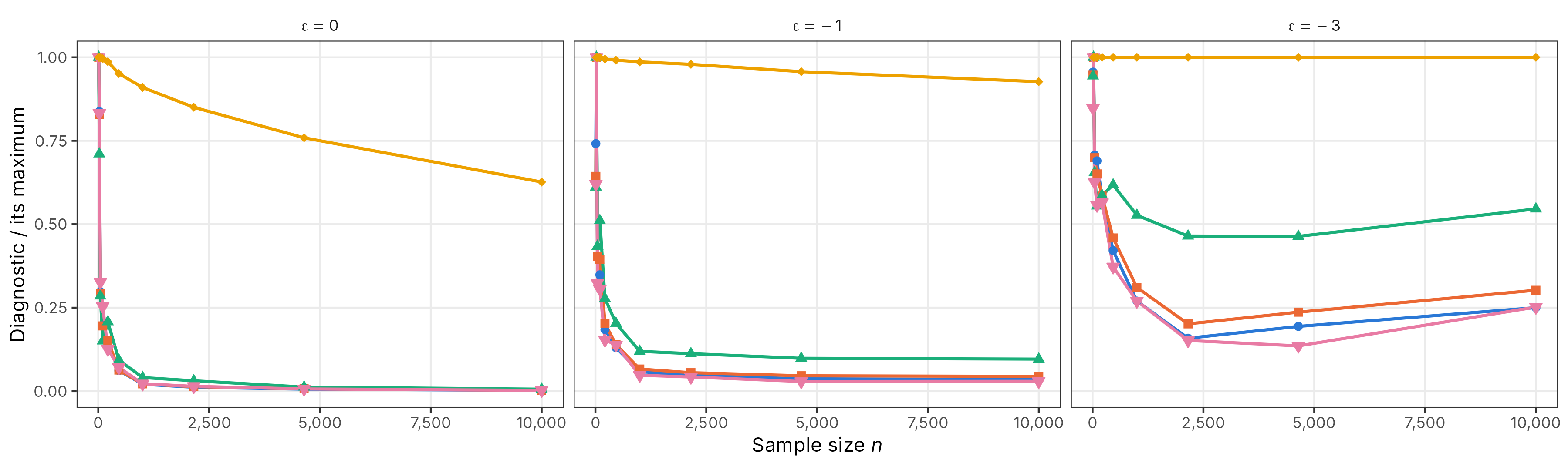}
  \end{minipage}%
  \hfill
  \begin{minipage}[c]{0.18\textwidth}
    \centering
    \includegraphics[width=\textwidth]{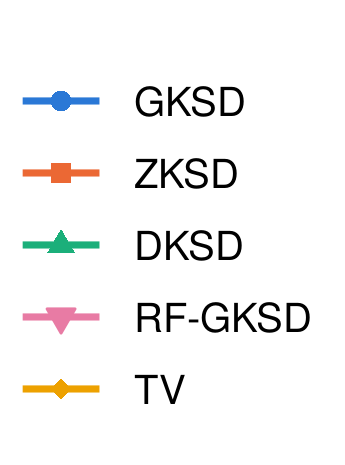}
  \end{minipage}
  \caption{Stein discrepancies (GKSD, ZKSD, DKSD), random feature Stein discrepancy (RF-GKSD) and the exact total variation distance (TV), divided by their maximum, against sample size $n$. All quantities are computed for a $d=15$ Ising chain target $\pi_1$
  in \eqref{eqn:ising-target}. Samples are from Glauber dynamics targeting
  $\pi_{1+\varepsilon}$: $\varepsilon = 0$ (left, correctly specified),
  $\varepsilon = -1$ (middle, sampler at $\beta = 0$) and $\varepsilon = -3$ (right, sampler at
  $\beta = -2$).}
  \label{fig:ising-traceplots}
\end{figure}

For each chain we evaluate the following discrepancies between the empirical distribution $\hat\pi_n$ of the first $n$ samples and $\pi_1$, listed in the order they appear in Figure~\ref{fig:ising-traceplots}: \textbf{GKSD}, the Gibbs kernel Stein discrepancy with exponential Hamming kernel and $\bar{r}=2$ (Section~\ref{ssec:hamming}); \textbf{ZKSD}, a kernel Stein discrepancy based on the locally balanced Markov jump Stein operator for $\pi_1$ (Section~\ref{sec:Stein discp}) with balancing function $g(t) = \sqrt{t}$ \citep{grathwohl_oops_2021}; \textbf{DKSD}, the discrete kernel Stein discrepancy of \citet{yang_goodness--fit_2018} (Section~\ref{sec:Stein discp}), based on the difference score function; \textbf{RF-GKSD}, a random-feature approximation to GKSD with $400$ random features (Section~\ref{ssec:RFGSD}); and \textbf{TV}, the exact total variation distance $\mathrm{TV}(\hat\pi_n, \pi_1) = \tfrac12\sum_{\mathbf{x}\in\mathcal{X}} |\hat\pi_n(\mathbf{x}) - \pi_1(\mathbf{x})|$ between $\hat\pi_n$ and the enumerated target. GKSD, ZKSD and DKSD all use the exponential Hamming kernel with $\bar{r}=2$, and all four Stein discrepancies are reported as squared discrepancies, $\mathcal{S}(\pi_1,\hat\pi_n)^2$. %For each kernel discrepancy with Stein kernel $k_\pi$, we report the V-statistic.

Figure~\ref{fig:ising-traceplots} shows the results. Each diagnostic is divided by its maximum over the run within each panel, so the curves show how each discrepancy changes with $n$ rather than its absolute level. The general trends are similar for all four Stein discrepancies. When the sampler targets $\pi_1$ ($\varepsilon = 0$), they decay towards zero, and when it does not ($\varepsilon = -1, -3$), they level off at clearly positive values. %RF-GKSD is noisier than the others, reflecting the variance of the random-feature approximation.
TV decreases in the correctly specified case but remains around $0.6$ at $n = 10^4$, because an empirical pmf over $2^{15} = 32{,}768$ states converges slowly in total variation, and it stays essentially at $1$ for $\varepsilon = -3$. GKSD reaches the same conclusions as ZKSD and DKSD using only the full conditionals of $\tilde\pi_1$, and RF-GKSD does so at cost linear in $n$.

\subsection{Bayesian Variable Selection}
\label{sec:bvs-setup}

We now consider the Bayesian variable selection problem of Example~\ref{ex:bvs}. The target $\pi$ is the marginal posterior \eqref{eqn:bvs-target} over $\gamma\in\{0,1\}^d$, and the Gibbs--Stein operator requires only the single-site conditionals \eqref{eqn:bvs-conditional}. We consider the standard random-scan Gibbs sampler (GS) and the tempered Gibbs sampler (TGS) of \citet{zanella_scalable_2019}, and assess the performance of Gibbs--Stein discrepancies compared to discrepancies based on the true probability mass function.

Three different scenarios are considered, inspired by the simulation designs used to benchmark GS and TGS in
\citet{zanella_scalable_2019}. We take $d = 10$ covariates in the full model (see Example~\ref{ex:bvs}) so that all $2^{10} = 1{,}024$
models can be enumerated. The exact posterior, the exact posterior inclusion probabilities (PIPs)
and the total variation distance are then available as ground truth. The prior and the resulting
marginal posterior probabilities are given in Appendix~\ref{app:bvs}. In all scenarios, the regression has $m = 100$ observations, the signal-to-noise ratio is $\mathrm{SNR} = 2$, and the prior inclusion probability is $h = 1/d = 0.1$.
The three scenarios differ by the true coefficient vector $\beta^{*}$ and the
correlation structure of the design, as follows:

\begin{enumerate}
    \item \textbf{Uncorrelated regressors.} All regressors are mutually uncorrelated, so the
    difficulty comes only from the size of the model space and not from collinearity. 
    \item \textbf{Blocks of correlated regressors.} Two disjoint blocks of three regressors with
    pairwise correlation $-0.4$ within each block, each block containing three active
    regressors. This tests performance under structured, block-wise collinearity. 
    \item \textbf{Two strongly correlated regressors.} A single active regressor is paired with an
    inactive regressor with correlation $0.99$. 
\end{enumerate}

%  A GS iteration updates one coordinate and requires one
% full-conditional evaluation, whereas a TGS iteration evaluates all $d$ full conditionals. We
% therefore view the samplers at matched cost: $n$ TGS iterations are placed at the same cost as
% $nd$ GS iterations.
We run GS for $n = 2\times10^{4}$ iterations and TGS for $n =2\times10^{3}$, which is the same number of full-conditional evaluations. %TGS uses the tempering scheme of \citet{zanella_scalable_2019}.
% NOTE: run lengths restored from your commented-out line; confirm they match the final figures.
For TGS samples, we calculate the weighted version of the Gibbs--Stein discrepancies.

\begin{figure}[htbp]
  \centering
  \begin{subfigure}[t]{0.495\textwidth}
    \centering
    \includegraphics[width=\linewidth]{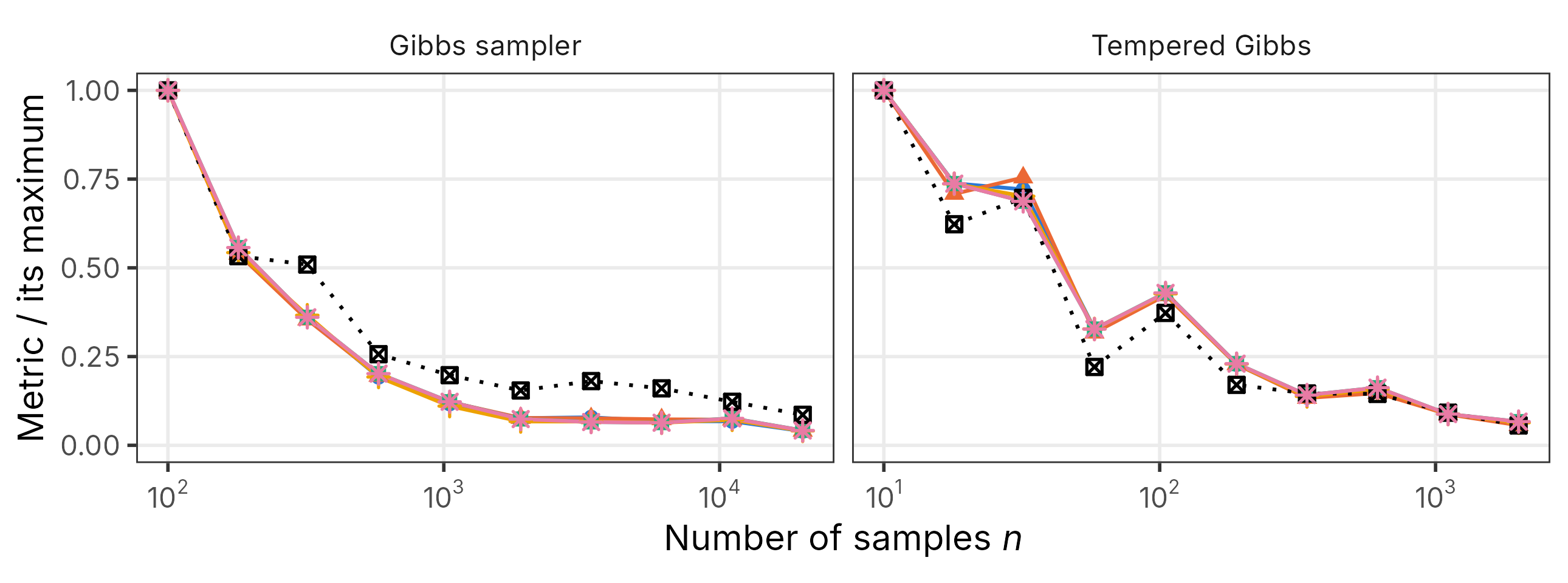}
    \caption{Scenario 1: uncorrelated.}
    \label{fig:bvs-decay-s1}
  \end{subfigure}\hfill
  \begin{subfigure}[t]{0.495\textwidth}
    \centering
    \includegraphics[width=\linewidth]{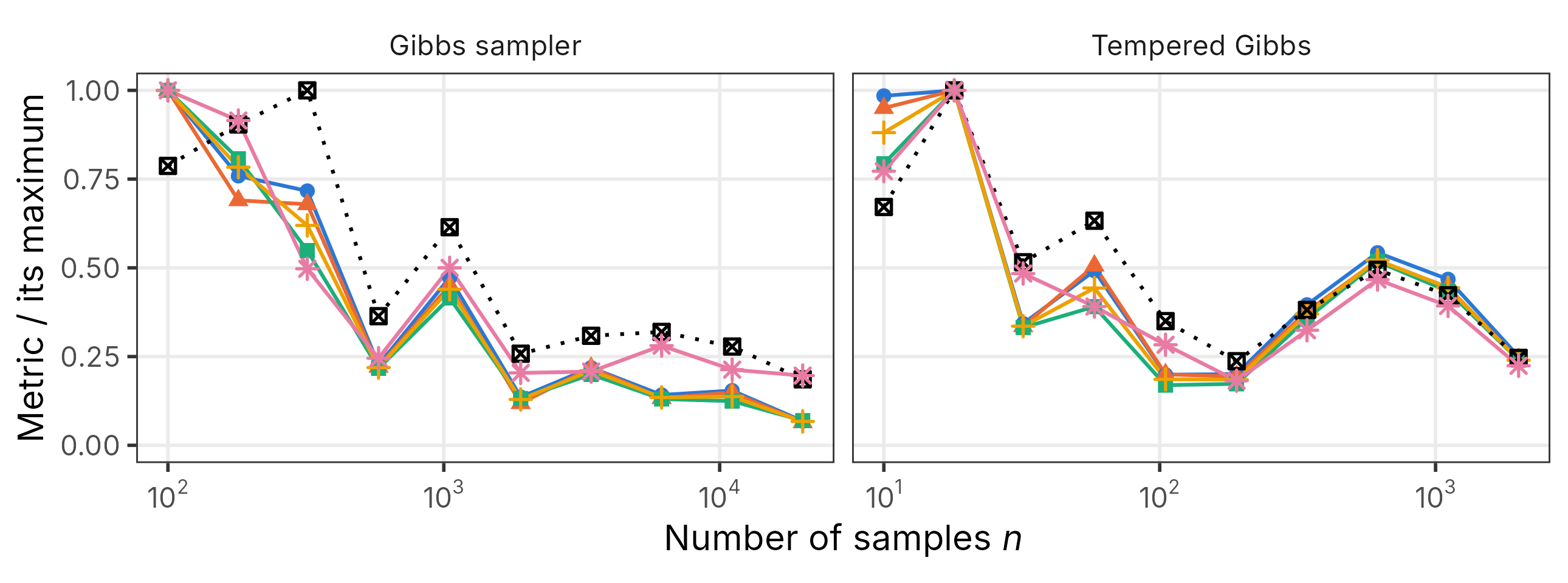}
    \caption{Scenario 2: correlated blocks.}
    \label{fig:bvs-decay-s2}
  \end{subfigure}

  \medskip
  \newsavebox{\plotbox}
  \sbox{\plotbox}{\includegraphics[width=0.495\textwidth]{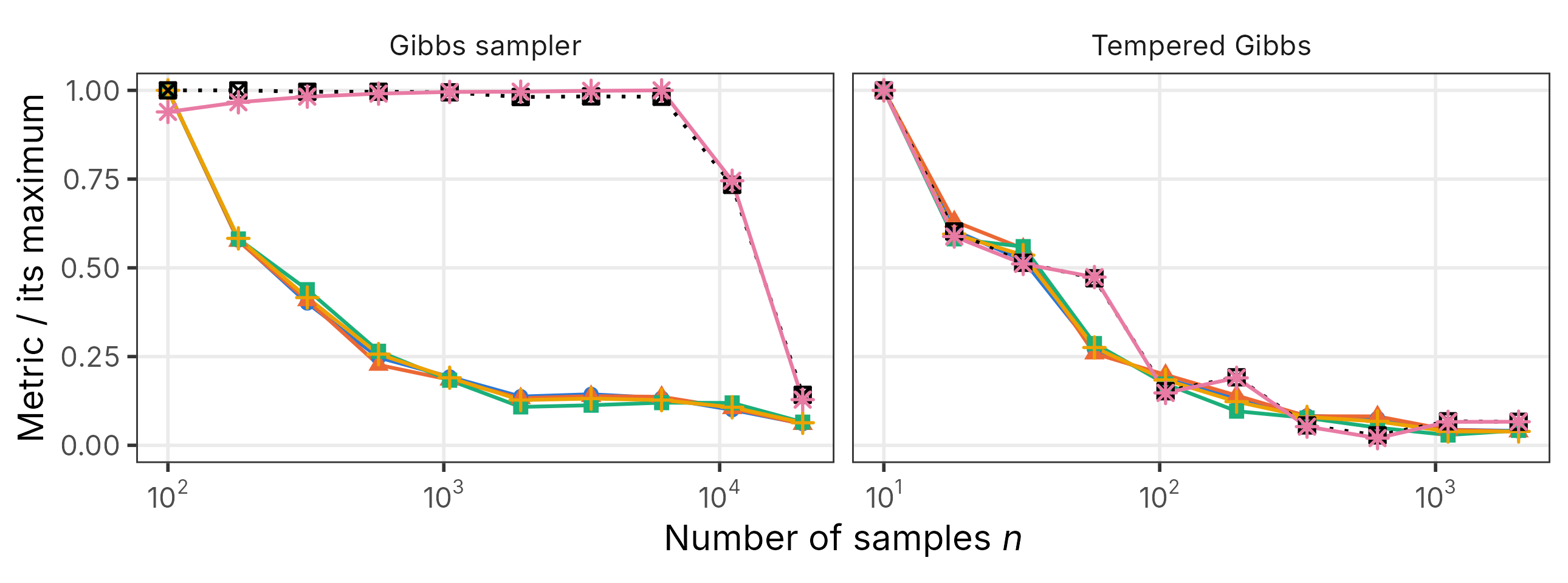}}%
  \begin{subfigure}[b]{0.495\textwidth}
    \centering
    \usebox{\plotbox}
    \caption{Scenario 3: correlated pair.}
    \label{fig:bvs-decay-s3}
  \end{subfigure}\hfill
  \begin{subfigure}[b]{0.495\textwidth}
    \centering
    \parbox[b][\ht\plotbox][c]{\linewidth}{\centering
      \includegraphics[height=0.9\ht\plotbox]{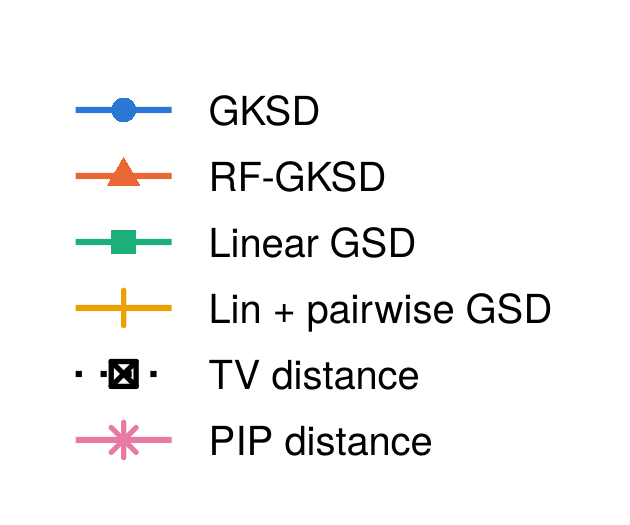}}
    \caption{Legend.}
  \end{subfigure}
  \caption{Each diagnostic divided by its maximum over the run, for GS (left panel of each pair)
  and cost-matched TGS (right panel of each pair).}
  \label{fig:bvs-decay}
\end{figure}

\begin{figure}[htbp]
  \centering
  \begin{subfigure}[t]{0.32\textwidth}
    \centering
    \includegraphics[width=\textwidth]{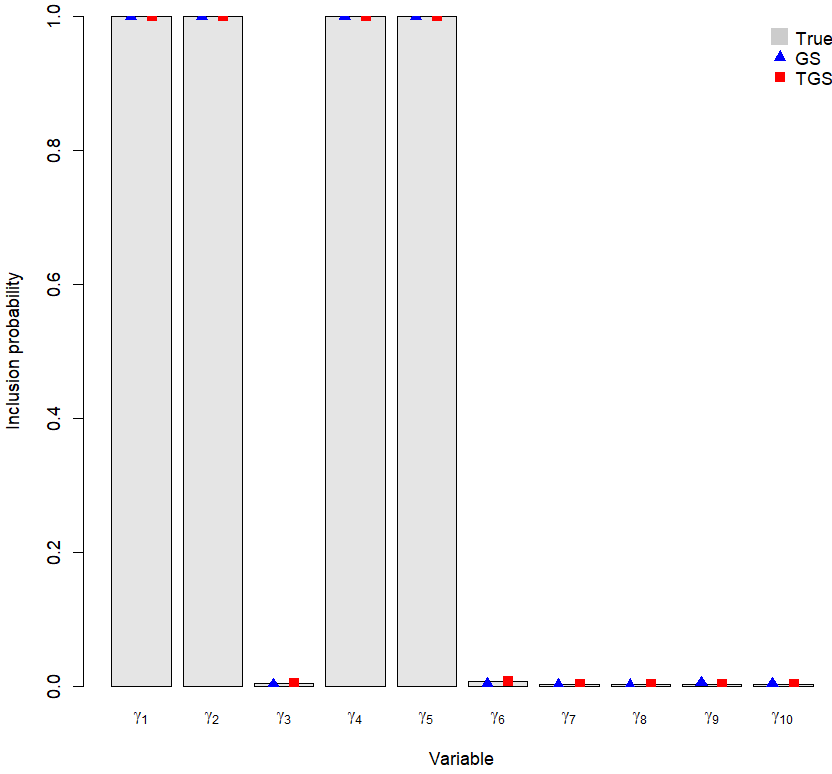}
    \caption{Scenario 1: uncorrelated.}
    \label{fig:bvs-pip-s1}
  \end{subfigure}\hfill
  \begin{subfigure}[t]{0.32\textwidth}
    \centering
    \includegraphics[width=\textwidth]{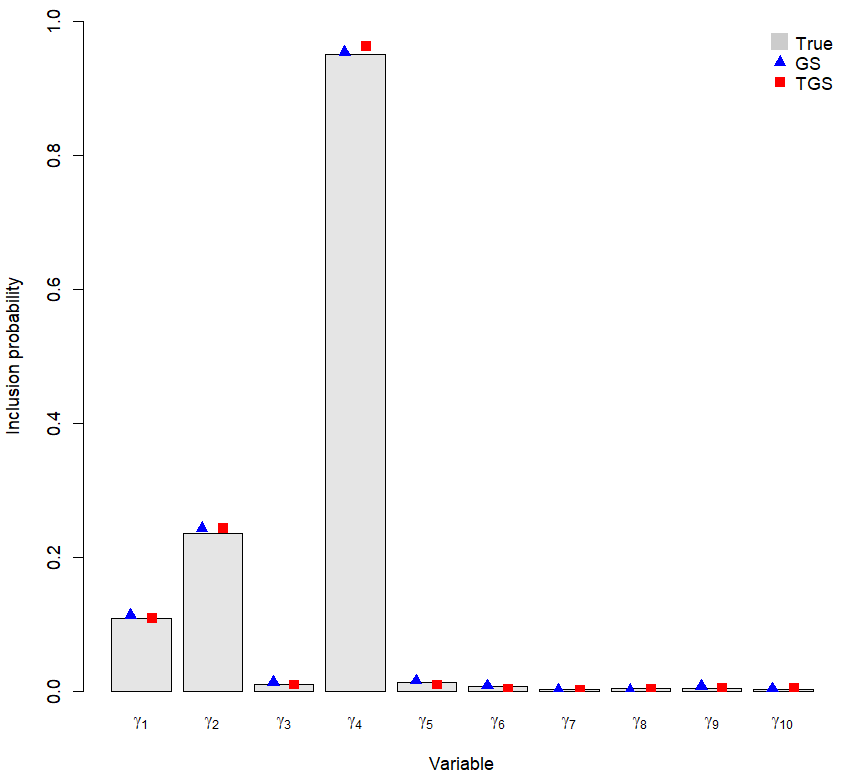}
    \caption{Scenario 2: correlated blocks.}
    \label{fig:bvs-pip-s2}
  \end{subfigure}\hfill
  \begin{subfigure}[t]{0.32\textwidth}
    \centering
    \includegraphics[width=\textwidth]{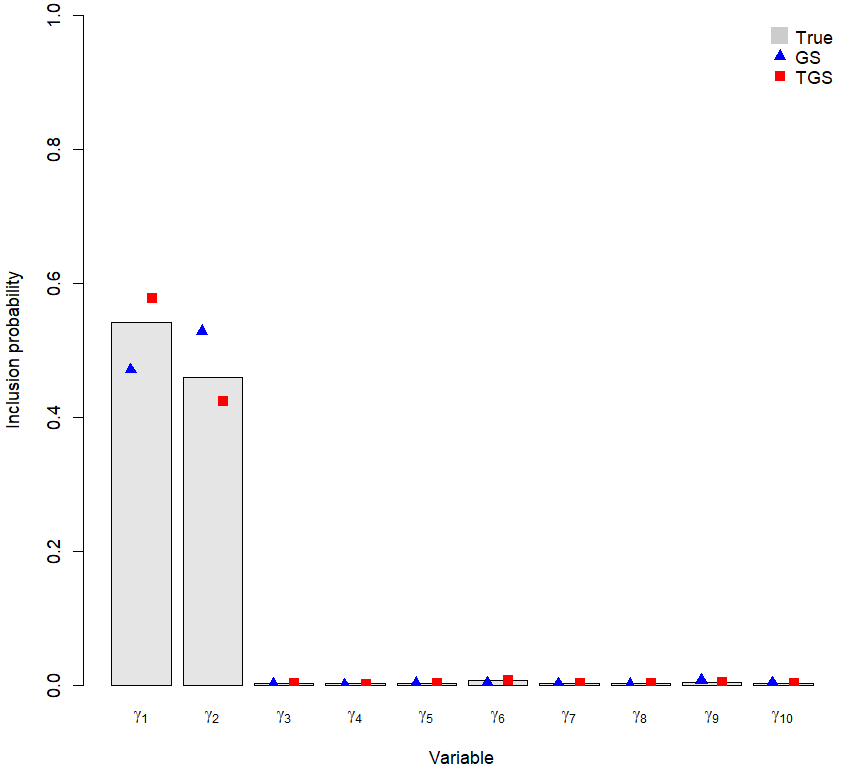}
    \caption{Scenario 3: correlated pair.}
    \label{fig:bvs-pip-s3}
  \end{subfigure}
  \caption{Exact PIPs (grey bars) and final estimates from GS (blue triangles) and TGS (red
  squares) for the three scenarios with $d=10$.}
  \label{fig:bvs-pip}
\end{figure}

We report four Gibbs--Stein discrepancies in the order they appear in the legend of Figure~\ref{fig:bvs-decay}:
GKSD with the exponential Hamming kernel (Section~\ref{ssec:hamming}); its random-feature
approximation RF-GKSD (Algorithm~\ref{alg:rf-gksd}) with 400 random features; and the Gibbs--Stein discrepancies with the first- and second-order polynomial kernels of Section~\ref{ssec:poly_kernel}, denoted Linear
GSD and Lin\,+\,pairwise GSD respectively.
% NOTE: check the four names and their order against legend.png; I could not see the image.
We also report the TV distance between the (weighted)
empirical distribution and the enumerated posterior, and the Euclidean distance between the estimated and exact posterior inclusion probabilities (PIP distance). Figure~\ref{fig:bvs-decay} shows each diagnostic divided by its maximum over the run and Figure~\ref{fig:bvs-pip} shows the estimated and exact PIPs at the end of each run. Here the Stein discrepancies are reported as $\mathcal{S}(\pi,Q)$ rather than its square, so that, like the TV and PIP distances, none of the plotted quantities is squared. Additional plots of the unscaled diagnostics are available in Appendix~\ref{app:bvs-extra-plots} for the purposes of comparing GS and TGS, but we suggest in Appendix~\ref{sec:conc} that caution may be required in using GSD to select between GS and its competitors.
%Figures~\ref{fig:bvs-s1}--\ref{fig:bvs-s3} show the six diagnostics against computational cost.

In Scenario~1, the posterior concentrates on a single model ($\gamma_1,\gamma_2,\gamma_4,\gamma_5$
included), and both samplers estimate the PIPs almost exactly (Figure~\ref{fig:bvs-pip-s1}). The proposed discrepancies align remarkably well with the true PIP distances, especially the linear GSD, which closely tracks the true PIP distance. %All four Stein discrepancies agree with TV and PIP distance that TGS is ahead of GS at every cost. (Figure~\ref{fig:bvs-decay-s1}).
Similarly, in Scenario~2, all four Stein
discrepancies show similar trends to TV and the PIP distance
(Figure~\ref{fig:bvs-decay}). %The quality of samples provided by both samplers is almost indistinguishable across the discrepancies and true distances. (Figure~\ref{fig:bvs-s2}).

In Scenario~3 the posterior is bimodal (PIPs $0.54$ and $0.46$ for $\gamma_1,\gamma_2$;
Figure~\ref{fig:bvs-pip-s3}). GS is stuck in one mode until the chain switches mode near $10^{4}$ iterations, but the GS Stein discrepancies decay smoothly throughout and do not respond to the switch (Figure~\ref{fig:bvs-decay-s3}). Since the GSD is separating, it is zero only once both modes are visited in the right proportions, so the limitation is a slow response to unvisited modes rather than a failure in the limit. This is the discrete counterpart of the blindness of score-based discrepancies to isolated modes and mixing proportions \citep{wenliang_blindness_2020}, which we discuss further in Section~\ref{sec:conc}.

\section{Conclusion}

In this paper, we kernelised the Gibbs--Stein operator and used it to define a measure of sample quality on binary spaces. The discrepancy has a sound theoretical basis and requires only the full conditionals, so it can be applied to the output of samplers that already evaluate all full conditionals without extra target evaluations. We provided theory for polynomial and exponential Hamming kernels, including the first spectral decomposition of a discrete KSD and associated advice for tuning the exponential Hamming kernel bandwidth. To address the $O(n^2)$ cost in the number of samples $n$, we proposed a random-feature approximation based on Walsh polynomials with cost $O(n)$. On the Ising model, the discrepancy decreased to zero for the correctly specified sampler and levelled off for the misspecified samplers. On Bayesian variable selection, it detected convergence for both the Gibbs and tempered Gibbs samplers but, as expected, did not detect the mode the Gibbs sampler missed in the initial iterations. The random-feature and polynomial approximations closely tracked the full discrepancy at a fraction of the cost.

The Bayesian variable selection example demonstrated a discrete analogue of the insensitivity of Stein discrepancies in continuous spaces to isolated modes \citep{wenliang_blindness_2020}. Since the Gibbs--Stein operator only compares each state with its single-coordinate-flip neighbours, samples in one mode can appear to have converged, despite entirely missing another mode. The same limitation applies when a sampler visits all (well-separated) modes but in incorrect proportions, since the operator depends only on local probability ratios and carries little information about the relative mass of well-separated modes. Enlarging the neighbourhood to better-connect the modes, for example through the generator from blocked Gibbs samplers or multiple Gibbs steps, is a natural remedy. However, this introduces the choice of blocks or number of steps as a tuning problem, which we leave for future work. Further, this approach requires additional computation about $\pi$ that grows with the size of the block or neighbourhood, making it considerably more expensive.

While the GSD can be used for hyperparameter tuning and sampler selection, we recommend caution in using it to select between GS and its competitors. In Appendix \ref{app:bvs-extra-plots}, we found that the GSD ranks GS above TGS, but sometimes to a lesser extent than expected given ground truth comparisons. We expect similar issues more generally when using any Stein discrepancy where the Stein operator used in the discrepancy matches or is similar to the generator of the process used for sampling, and we will investigate this in future work.

Beyond the applications considered here, the Gibbs--Stein discrepancy could be used directly for goodness-of-fit testing, using the bootstrap procedures of \citet{liu_kernelized_2016,yang_goodness--fit_2018} for independent samples or the wild bootstrap of \citet{chwialkowski_kernel_2016} for correlated samples. It could also be used for thinning Markov chain output \citep{riabiz_optimal_2022} and, with a gradient-free variant of SVGD \citep{han_stein_2020}, as the basis of a sampling algorithm in binary spaces.

Finally, the approach extends to general discrete spaces where each coordinate can take $L$ values. This can either be through a locally balanced Barker--Stein operator over single-flip neighbours based on \citet{zanella_informed_2020} (Lemma~\ref{lem:barker}), or through the full Gibbs generator, which involves all $dL$ neighbours and is feasible only for small $L$. Comparing the two constructions is an interesting direction for future work.

\label{sec:conc}

\section*{Supplementary Materials}
R code implementing the GKSD, RF-GKSD, ZKSD and DKSD, together with scripts to reproduce the Ising and Bayesian variable selection experiments and figures, is available at \url{https://github.com/Nars98/Gibbs-Stein-Discrepancy}.

\bibliographystyle{apalike}  
\bibliography{references}  %%% Remove comment to use the external .bib file (using bibtex).

\appendix

\section{Stein Operators}

\subsection{Discrete KSD}

\label{app:DKSD}

Given a cyclic permutation $\neg$ on $\mathcal{X}$, for any vector 
$\mathbf{x} = (x_1, \ldots, x_d)^\top \in \mathcal{X}$, define
\[
\neg_i \mathbf{x} := (x_1, \ldots, x_{i-1}, \neg x_i, x_{i+1}, \ldots, x_d)^\top.
\]

For any function $f : \mathcal{X} \to \mathbb{R}$, define the (partial) difference operator
\[
\Delta_{x_i} f(\mathbf{x}) := f(\mathbf{x}) - f(\neg_i \mathbf{x}), \quad i = 1, \ldots, d,
\]
and write
\[
\Delta f(\mathbf{x}) = \bigl(\Delta_{x_1} f(\mathbf{x}), \ldots, \Delta_{x_d} f(\mathbf{x})\bigr)^\top.
\]

Define the (difference) score function as
\[
s_\pi(\mathbf{x}) := \frac{\Delta \pi(\mathbf{x})}{\pi(\mathbf{x})},
\]
with components
\begin{equation*}
(s_\pi(\mathbf{x}))_i = \frac{\Delta_{x_i} \pi(\mathbf{x})}{\pi(\mathbf{x})} 
= 1 - \frac{\pi(\neg_i \mathbf{x})}{\pi(\mathbf{x})}, 
\quad i = 1, \ldots, d.
\end{equation*}

\citet{yang_goodness--fit_2018} define the Stein operator acting on $f=(f_1,\ldots,f_d)^\top:\mathcal{X}\to\mathbb{R}^d$ as
\begin{equation*}
\mathcal{A}_\pi f(\mathbf{x}) := s_\pi(\mathbf{x})^\top f(\mathbf{x}) - \mathrm{tr}\bigl(\Delta^* f(\mathbf{x})\bigr)
= \sum_{i=1}^d \bigl\{(s_\pi(\mathbf{x}))_i f_i(\mathbf{x}) - \Delta^*_{x_i} f_i(\mathbf{x})\bigr\},
\end{equation*}
where $\Delta^*$ is defined as $\Delta$ with $\neg$ replaced by its inverse $\neg^{-1}$. For a positive-definite kernel $k$, the kernel discrete Stein discrepancy is
\begin{equation*}
\mathrm{DKSD}(\pi , Q)^2 = \mathbb{E}_{\mathbf{x},\mathbf{x}'\sim Q}\bigl[\kappa_D(\mathbf{x},\mathbf{x}')\bigr],
\end{equation*}
\[
\kappa_D(\mathbf{x},\mathbf{x}') = s_\pi(\mathbf{x})^\top k(\mathbf{x},\mathbf{x}')\, s_\pi(\mathbf{x}') - s_\pi(\mathbf{x})^\top \Delta^*_{\mathbf{x}'} k(\mathbf{x},\mathbf{x}') - \Delta^*_{\mathbf{x}} k(\mathbf{x},\mathbf{x}')^\top s_\pi(\mathbf{x}') + \mathrm{tr}\bigl(\Delta^*_{\mathbf{x}}\Delta^*_{\mathbf{x}'} k(\mathbf{x},\mathbf{x}')\bigr).
\]
\subsection{Zanella--Stein Discrepancy}

For each $\mathbf{x} \in \mathcal{X}$, specify a set $\partial \mathbf{x} \subset \mathcal{X}$ as the neighbourhood of $\mathbf{x}$, and let $g:(0,\infty)\to(0,\infty)$ be a balancing function, that is, $g(t) = t\,g(1/t)$ for all $t>0$, for example $g(t)=\sqrt{t}$. Then, the Markov jump process with infinitesimal generator
\begin{equation}   
    \label{eq:Zanella operator}
    \mathcal{A}_z f(\mathbf{x}) = \sum_{\mathbf{y} \in \partial \mathbf{x}} 
    g\!\left( \frac{\pi(\mathbf{y})}{\pi(\mathbf{x})} \right) \bigl[f(\mathbf{y}) - f(\mathbf{x})\bigr],
\end{equation}
satisfies the detailed balance equations on $\mathcal{X}$ with respect to $\pi$.

Assuming the process is also ergodic, for any positive-definite graph kernel $k$ on the graph $\mathcal{G}$ with vertex set $\mathcal{X}$ and edges given by the neighbourhoods $\partial\mathbf{x}$ \citep[see][]{hodgkinson_reproducing_2021,baum_kernel_2023}, applying Proposition 1 of \citet{hodgkinson_reproducing_2021} to $\mathcal{A}_z$ and $k$ yields a reproducing Stein kernel for $\pi$:
\[
k_z(\mathbf{x}, \mathbf{y}) =
\sum_{\substack{\mathbf{x}' \in \partial \mathbf{x} \\ \mathbf{y}' \in \partial \mathbf{y}}}
g\!\left( \frac{\pi(\mathbf{x}')}{\pi(\mathbf{x})} \right)
g\!\left( \frac{\pi(\mathbf{y}')}{\pi(\mathbf{y})} \right)
\bigl[
k(\mathbf{x}', \mathbf{y}') - k(\mathbf{x}', \mathbf{y}) - k(\mathbf{x}, \mathbf{y}') + k(\mathbf{x}, \mathbf{y})
\bigr].
\]
The Zanella kernel Stein discrepancy is then
\begin{equation*}
\mathrm{ZKSD}(\pi , Q)^2 = \mathbb{E}_{\mathbf{x},\mathbf{x}'\sim Q}\bigl[k_z(\mathbf{x},\mathbf{x}')\bigr].
\end{equation*}

\subsection{Optimisation over RKHS}
\label{app:stein_optim}

The kernelised GSD can be obtained by taking $\mathcal{G}$ in \eqref{eqn:stein_discp} to be $\{\mathcal{A}h : \|h\|_{\mathcal{H}_k}\le 1\}$, which is the unit ball of $\mathcal{H}_{k_G}=\{\mathcal{A}h : h\in\mathcal{H}_k\}$, the RKHS of $k_G$. This gives the RKHS norm of the mean element associated with $k_G$:
\begin{align*}
\mathcal{S}(\pi,Q) &= \sup_{\|g\|_{\mathcal{H}_{k_G}}\le 1} \mathbb{E}_Q[g(\mathbf{X})] \\
&= \sup_{\|g\|_{\mathcal{H}_{k_G}}\le 1} \big\langle g,\ \mathbb{E}_Q[k_G(\cdot,\mathbf{X})]\big\rangle_{\mathcal{H}_{k_G}} \\
&= \big\|\mathbb{E}_Q[k_G(\cdot,\mathbf{X})]\big\|_{\mathcal{H}_{k_G}},
\end{align*}
attained at $g^\star \propto \mathbb{E}_Q[k_G(\cdot,\mathbf{X})]$. Squaring and applying the reproducing property gives
\[
\mathcal{S}(\pi,Q)^2 = \mathbb{E}_{\mathbf{X},\mathbf{X}'\sim Q}\big[k_G(\mathbf{X},\mathbf{X}')\big],
\]
where $\mathbf{X},\mathbf{X}'$ are independent.
\subsection{Full Form of Gibbs kernel}
\label{app:GKSD-eq}

\emph{Single-operator terms.} $P_{\mathbf{x}}$ acts on the first argument, resampling coordinate $i$
of $\mathbf{x}$:
\begin{equation}
\label{eqn:Px-explicit}
P_{\mathbf{x}}k(\mathbf{x},\mathbf{y}) = \frac{1}{d}\sum_{i=1}^d
\Big\{ \pi(x_i=1\mid \mathbf{x}_{-i})\,k(\mathbf{x}_{1,-i},\mathbf{y})
+ \big(1-\pi(x_i=1\mid \mathbf{x}_{-i})\big)\,k(\mathbf{x}_{-1,-i},\mathbf{y}) \Big\}.
\end{equation}
Similarly, $P_{\mathbf{y}}$ acts on the second argument, resampling coordinate $j$ of $\mathbf{y}$:
\begin{equation}
\label{eqn:Py-explicit}
P_{\mathbf{y}}k(\mathbf{x},\mathbf{y}) = \frac{1}{d}\sum_{j=1}^d
\Big\{ \pi(y_j=1\mid \mathbf{y}_{-j})\,k(\mathbf{x},\mathbf{y}_{1,-j})
+ \big(1-\pi(y_j=1\mid \mathbf{y}_{-j})\big)\,k(\mathbf{x},\mathbf{y}_{-1,-j}) \Big\}.
\end{equation}

\emph{Double-operator term.} $P_{\mathbf{x}}P_{\mathbf{y}}$ resamples one coordinate of each argument
independently, giving a $1/d^2$-weighted sum over all coordinate pairs $(i,j) \in [d]^2$
and all four combinations of endpoint values:
\begin{align}
\label{eqn:PxPy-explicit}
P_{\mathbf{x}}P_{\mathbf{y}}k(\mathbf{x},\mathbf{y})
= \frac{1}{d^2}\sum_{i=1}^d \sum_{j=1}^d
\Big\{ \, & \pi(x_i=1\mid \mathbf{x}_{-i})\,\pi(y_j=1\mid \mathbf{y}_{-j})\,
k(\mathbf{x}_{1,-i}, \mathbf{y}_{1,-j}) \nonumber \\
+\ & \pi(x_i=1\mid \mathbf{x}_{-i})\,\big(1-\pi(y_j=1\mid \mathbf{y}_{-j})\big)\,
k(\mathbf{x}_{1,-i}, \mathbf{y}_{-1,-j}) \nonumber \\
+\ & \big(1-\pi(x_i=1\mid \mathbf{x}_{-i})\big)\,\pi(y_j=1\mid \mathbf{y}_{-j})\,
k(\mathbf{x}_{-1,-i}, \mathbf{y}_{1,-j}) \nonumber \\
+\ & \big(1-\pi(x_i=1\mid \mathbf{x}_{-i})\big)\,\big(1-\pi(y_j=1\mid \mathbf{y}_{-j})\big)\,
k(\mathbf{x}_{-1,-i}, \mathbf{y}_{-1,-j}) \, \Big\}.
\end{align}

\section{Proofs}
\subsection{Proof of Lemma \ref{lem:unique}} \label{app:proof_unique}

\begin{proof}
Assumption \ref{ass:welldefined}, along with the context of $\pi$ being a probability mass function, ensures that the full-conditionals are well-defined. Assumption \ref{ass:connected} is a sufficient condition for uniform random-scan Gibbs sampling in binary spaces to be irreducible on $\text{supp}(\pi)$ and it is naturally aperiodic, hence $\pi$ is the unique invariant distribution and the Markov chain is uniformly (geometrically) ergodic. By Assumption~\ref{ass:welldefined}, every state outside $\text{supp}(\pi)$ moves into $\text{supp}(\pi)$ in one step with probability one, so such states are transient and do not affect these conclusions.
\end{proof}

\subsection{Proof of Lemma \ref{lem:barker}}
\label{app:glauber-zanella}

For $\mathbf{x}\in\mathcal{X}$ and $i\in[d]$, let $\mathbf{x}^i=\mathbf{x}_{-x_i,-i}$ denote the configuration obtained by flipping the $i$th coordinate of $\mathbf{x}$. The neighbourhood of $\mathbf{x}$ is therefore
\[
\partial\mathbf{x}=\{\mathbf{x}^1,\ldots,\mathbf{x}^d\},
\]
which induces the $d$-dimensional hypercube graph. Since each move is reversible ($\mathbf{y}\in \partial\mathbf{x}$ if and only if $\mathbf{x}\in \partial\mathbf{y}$), this graph is undirected. Moreover, by Assumption~\ref{ass:connected}, the graph is connected, implying that the associated Markov chain is irreducible.

For each coordinate $i$, exactly one of $\mathbf{x}_{1,-i}$ and $\mathbf{x}_{-1,-i}$ coincides with the current state $\mathbf{x}$, while the other equals the bit-flipped configuration $\mathbf{x}^i$. Consequently, each summand in \eqref{eqn:glauber-kernel} can be written as
\[
w_i(\mathbf{x})\{f(\mathbf{x}^i)-f(\mathbf{x})\},
\]
where
\[
w_i(\mathbf{x})
=
\begin{cases}
\pi(x_i=1\mid \mathbf{x}_{-i}), & x_i=-1,\\[1ex]
\pi(x_i=-1\mid \mathbf{x}_{-i}), & x_i=1.
\end{cases}.
\]

Using the Gibbs full conditional,
\[
\pi(x_i\mid \mathbf{x}_{-i})
=
\frac{\pi(\mathbf{x})}
{\pi(\mathbf{x})+\pi(\mathbf{x}^i)},
\]
it follows that
\[
w_i(\mathbf{x})
=
\frac{\pi(\mathbf{x}^i)}
{\pi(\mathbf{x})+\pi(\mathbf{x}^i)}
=
\frac{\pi(\mathbf{x}^i)/\pi(\mathbf{x})}
{1+\pi(\mathbf{x}^i)/\pi(\mathbf{x})}.
\]

Introducing the Barker balancing function
\[
g(t)=\frac{t}{1+t},
\]
we obtain
\[
w_i(\mathbf{x})
=
g\!\left(\frac{\pi(\mathbf{x}^i)}{\pi(\mathbf{x})}\right).
\]

Substituting into \eqref{eqn:glauber-kernel} yields
\begin{equation}
(\mathcal{A}f)(\mathbf{x})
=
\frac{1}{d}
\sum_{i=1}^d
g\!\left(
\frac{\pi(\mathbf{x}^i)}{\pi(\mathbf{x})}
\right)
\{f(\mathbf{x}^i)-f(\mathbf{x})\}.
\label{eqn:glauber-zanella}
\end{equation}

Equation~\eqref{eqn:glauber-zanella} is precisely the generator of the locally balanced Markov process of \citet{zanella_informed_2020} up to a normalisation constant of $\frac{1}{d}$, restricted to the hypercube neighbourhood $\partial\mathbf{x}$ with Barker balancing function $g(t)=t/(1+t)$. Therefore, the Glauber dynamics considered throughout this paper can be viewed as a particular locally balanced process.

\subsection{Proof of Proposition~\ref{prop:gksd_convergence}}

\label{app:gksd_convergence_proof}

\begin{proof}
Since $\mathcal{X}$ is finite, $k$ is $C_0$-universal if and only if its Gram matrix $K=\{k(\mathbf{x},\mathbf{y})\}_{\mathbf{x},\mathbf{y}\in\mathcal{X}}$ is strictly positive definite, in which case the reproducing kernel Hilbert space associated with $k$, $\mathcal{H}_k$, contains every function $h:\mathcal{X}\to\mathbb{R}$. Since $\mathcal{S}(\pi,\mu)$ is the supremum of $|\mathbb{E}_\mu[\mathcal{A}h]|$ over the unit ball of $\mathcal{H}_k$, it follows that $\mathcal{S}(\pi,\mu)=0$ if and only if $\mathbb{E}_\mu[\mathcal{A}h]=0$ for all $h:\mathcal{X}\to\mathbb{R}$.

Since $\pi P=\pi$, we have $\mathbb{E}_\pi[\mathcal{A}h]=0$ for all $h$, so the range of $\mathcal{A}$ lies in the subspace of functions with mean zero under $\pi$, which has dimension $|\mathcal{X}|-1$. Next, the kernel of $\mathcal{A}$ is the constants. Suppose $Ph=h$. By Lemma~\ref{lem:unique}, $P$ is irreducible on $\text{supp}(\pi)$, so $h$ is constant, equal to $c$ say, on $\text{supp}(\pi)$. If $\pi(\mathbf{x})=0$, then by Assumption~\ref{ass:welldefined} every single-coordinate neighbour of $\mathbf{x}$ lies in $\text{supp}(\pi)$, and $P$ moves from $\mathbf{x}$ to one of them with probability one, so $h(\mathbf{x})=(Ph)(\mathbf{x})=c$. Therefore, the range of $\mathcal{A}$ has dimension $|\mathcal{X}|-1$ and is exactly the set of functions with mean zero under $\pi$.

Now suppose $\mathcal{S}(\pi,\mu)=0$. For any $\mathbf{z}\in\mathcal{X}$, choose $h$ with $\mathcal{A}h=\mathbbm{1}_{\{\mathbf{z}\}}-\pi(\mathbf{z})$, which has mean zero under $\pi$; then $0=\mathbb{E}_\mu[\mathcal{A}h]=\mu(\mathbf{z})-\pi(\mathbf{z})$, so $\mu=\pi$. Conversely, $\mathcal{S}(\pi,\pi)=0$ since $\mathbb{E}_\pi[\mathcal{A}h]=0$ for all $h$. Hence $\mathcal{S}(\pi,\cdot)$ is separating.

For convergence determination, suppose $\mathcal{S}(\pi,\mu_n)\to0$. The map $\mu\mapsto\mathcal{S}(\pi,\mu)$ is continuous on the probability simplex over $\mathcal{X}$, which is compact, so every subsequence of $(\mu_n)$ has a further subsequence converging to some $\mu^\ast$, and by continuity $\mathcal{S}(\pi,\mu^\ast)=0$. Hence $\mu^\ast=\pi$, and since every subsequence has a further subsequence converging to $\pi$, $\mu_n\to\pi$.
\end{proof}

\subsection{Proof of Proposition \ref{prop:poly}} \label{app:proof_poly}

\begin{proof}

Following standard derivations of Stein discrepancies with finite-basis kernels \citep[see e.g. Appendix A of ][]{Srinivasan2025}, the polynomial Gibbs--Stein discrepancy is
   \begin{align*}
    \mathcal{S}_{k_{\leq r}}(\pi,Q) &= \sup_{\beta \in \mathbb{R}^J: \|\beta\|_2\leq 1} \left| \mathbb{E}_{\mathbf{x}\sim Q}\left[\sum_{S\subseteq [d]: \,  |S|\leq r} \sqrt{\omega_{|S|}} \beta_S \mathcal{A}W_S(\mathbf{x})\right]\right|\\
   &= \sqrt{\sum_{S\subseteq [d]: \,  |S|\leq r}  \omega_{|S|} \left(\mathbb{E}_{\mathbf{x}\sim Q}[\mathcal{A} W_S(\mathbf{x})]\right)^2},
   \end{align*}
where $J = \sum_{i=0}^r \binom{d}{i}$.

% Define $(\mathcal{T}_i f)(x) = \mathbb{E}_{\pi}[f(x_{-i},X_i)|X_{-i}=x_{-i}]$ and recall the random-scan Gibbs Stein operator is $\mathcal{A} f = \frac{1}{d} \sum_{i=1}^d (\mathcal{T}_i f - f)$.For $i \notin S$, $W_S(X)$ is not a function of coordinate $i$ so $\mathcal{T}_i W_S(X) = \mathbb{E}_{\pi}[W_S(X)|X_{-i}=x_{-i}] = W_S(X)$ and $\mathcal{T}_i W_S(x) - W_S(X) = 0$.
Recall the random-scan Gibbs--Stein operator is $\mathcal{A}f(\mathbf{x}) = \frac1d\sum_{i=1}^d\{\mathbb{E}_\pi[f(\mathbf{X})\mid\mathbf{X}_{-i}=\mathbf{x}_{-i}] - f(\mathbf{x})\}$. For $i \notin S$, $W_S(\mathbf{x})$ is not a function of coordinate $i$ so $\mathbb{E}_{\pi}[W_S(\mathbf{X})|\mathbf{X}_{-i}=\mathbf{x}_{-i}] = W_S(\mathbf{x})$ and $\mathbb{E}_{\pi}[W_S(\mathbf{X})|\mathbf{X}_{-i}=\mathbf{x}_{-i}] - W_S(\mathbf{x}) = 0$.
For $i \in S$, we can factor out coordinate $i$ so
\begin{align*}
    \mathbb{E}_{\pi}[W_S(\mathbf{X})|\mathbf{X}_{-i}=\mathbf{x}_{-i}] - W_S(\mathbf{x}) &= \mathbb{E}_{\pi}[W_S(\mathbf{X})|\mathbf{X}_{-i}=\mathbf{x}_{-i}] - W_S(\mathbf{x})\\
    &= \mathbb{E}_{\pi}[X_i W_{S\setminus\{i\}}(\mathbf{X})|\mathbf{X}_{-i}=\mathbf{x}_{-i}] - W_S(\mathbf{x})\\
    &= W_{S\setminus\{i\}}(\mathbf{x}) \mathbb{E}_{\pi}[X_i |\mathbf{X}_{-i}=\mathbf{x}_{-i}] - W_S(\mathbf{x})\\
    &= W_{S\setminus\{i\}}(\mathbf{x}) m_i(\mathbf{x}_{-i}) - W_S(\mathbf{x}),
\end{align*}
where we define $m_i(\mathbf{x}_{-i})=\mathbb{E}_{\pi}[X_i |\mathbf{X}_{-i}=\mathbf{x}_{-i}]$, which is the conditional mean stored in local (Zanella-style) Gibbs samplers. Therefore we have that $\mathcal{A} W_S(\mathbf{x}) = \frac{1}{d} \sum_{i \in S}  \left[W_{S\setminus\{i\}}(\mathbf{x}) m_i(\mathbf{x}_{-i}) - W_S(\mathbf{x})\right]$.
% \begin{align*}
%     \mathcal{A} W_S(x) %&= \frac{1}{d} \sum_{i \in S}  W_{S\setminus\{i\}}(X)( m_i(x_{-i}) - X_i)\\
%     %
%     &= \frac{1}{d} \sum_{i \in S}  W_{S\setminus\{i\}}(x) m_i(x_{-i}) - W_S(x),
% \end{align*}
% and we have the stated result,
% \begin{align*}
%     \mathcal{S}_{k_{\leq r}}(\pi,Q) &= \sqrt{\sum_{S\subseteq [d]: \,  |S|\leq r} \omega_{|S|}\left(\frac{1}{d} \sum_{i \in S}    \mathbb{E}_{Q}[W_{S\setminus\{i\}}(x)m_i(x_{-i})] - \mathbb{E}_{Q}[W_S(x)]\right)^2}.
% \end{align*}

To proceed with the implications for uniform and product Bernoulli distributions, recall that $\mathbb{E}_{\pi}[\mathcal{A} W_S(\mathbf{x})] = 0$ and define $\Delta_{Q-\pi} f(\mathbf{x}) = \mathbb{E}_Q[f(\mathbf{x})] - \mathbb{E}_{\pi}[f(\mathbf{x})]$. Therefore
\begin{align*}
    \mathcal{S}_{k_{\leq r}}(\pi,Q)^2 &= \sum_{S\subseteq [d]: \,  |S|\leq r}  \omega_{|S|} \left(\mathbb{E}_{Q}[\mathcal{A} W_S(\mathbf{x})]\right)^2\\
   &= \sum_{S\subseteq [d]: \,  |S|\leq r}  \omega_{|S|} \Delta_{Q-\pi}[\mathcal{A} W_S(\mathbf{x})]^2\\
   %
   % &= \sum_{S\subseteq [d]: \,  |S|\leq r}  \omega_{|S|} \left(\mathbb{E}_{Q}\left[\frac{1}{d} \sum_{i \in S}  W_{S\setminus\{i\}}(x) m_i(x_{-i}) - W_S(x)\right] - \mathbb{E}_{\pi}\left[\frac{1}{d} \sum_{i \in S}  W_{S\setminus\{i\}}(x) m_i(x_{-i}) - W_S(x)\right]\right)^2\\
   %
   &= \sum_{S\subseteq [d]: \,  |S|\leq r} \omega_{|S|}\left(\frac{1}{d} \sum_{i \in S}    \left(\Delta_{Q-\pi}[W_{S\setminus\{i\}}(\mathbf{x})m_i(\mathbf{x}_{-i})] - \Delta_{Q-\pi}[W_S(\mathbf{x})]\right)\right)^2.
\end{align*}

For uniform distributions on the hypercube $\{-1,1\}^d$, $m_i(\mathbf{x}_{-i})=\mathbb{E}_{\pi}[x_i |\mathbf{X}_{-i}=\mathbf{x}_{-i}] = 0$ for all $i\in[d]$, so
\begin{align*}
    \mathcal{S}_{k_{\leq r}}(\pi,Q) %&= \sqrt{\sum_{S\subseteq [d]: \,  |S|\leq r} \omega_{|S|}\left(\frac{1}{d} \sum_{i \in S} - \left(\mathbb{E}_{x\sim Q}[W_S(x)] - \mathbb{E}_{x\sim \pi}[W_S(x)]\right)\right)^2}\\
   &= \sqrt{\sum_{S\subseteq [d]: \,  |S|\leq r} \frac{\omega_{|S|} |S|^2}{d^2}\Delta_{Q-\pi}[W_S(\mathbf{x})]^2},
\end{align*}
which is a weighted Euclidean distance between non-central (mixed) moments.

To prove the result for product (independent) Bernoulli distributions, we will proceed via proof by induction. In the product (independent) Bernoulli case, $m_i(\mathbf{x}_{-i})=\mathbb{E}_{\pi}[x_i |\mathbf{X}_{-i}=\mathbf{x}_{-i}] = \mathbb{E}_{\pi}[x_i] = m_i$, i.e.\ a function that does not involve $\mathbf{x}_{-i}$.%expectation with respect to $\pi$. 

For $r=0$, $ \mathcal{S}_{k_{\leq 0}}(\pi,Q)^2=0$. Now consider $r=1$. We have 
\begin{align*}
    \mathcal{S}_{k_{\leq 1}}(\pi,Q)^2 &= \sum_{S\subseteq [d]: \,  |S|\leq 1} \left(\frac{1}{d} \sum_{i \in S}  \left(\Delta_{Q-\pi}[W_{S\setminus\{i\}}(\mathbf{x})m_i(\mathbf{x}_{-i})]  - \Delta_{Q-\pi}[W_S(\mathbf{x})]\right)\right)^2\\
   &= \frac{1}{d^2 }\sum_{i=1}^d \left( \Delta_{Q-\pi}[W_{\emptyset}(\mathbf{x})] m_i - \Delta_{Q-\pi}[x_i]\right)^2\\
   &= \frac{1}{d^2}\sum_{i=1}^d  \Delta_{Q-\pi}[x_i]^2,
\end{align*}
which is zero if and only if $\mathbb{E}_{\mathbf{x}\sim Q}[x_i] = \mathbb{E}_{\mathbf{x}\sim \pi}[x_i]$ for all $i \in [d]$.

The squared GSD for polynomial order $r$ can be decomposed as follows:
\begin{align*}
    \mathcal{S}_{k_{\leq r}}(\pi,Q) &= \sqrt{\sum_{S\subseteq [d]: \,  |S|\leq r} \left(\mathbb{E}_{\mathbf{x}\sim Q}[\mathcal{A} W_S(\mathbf{x})]\right)^2}\\
   &= \sqrt{\sum_{S\subseteq [d]: \,  |S| \leq r-1} \left(\mathbb{E}_{\mathbf{x}\sim Q}[\mathcal{A} W_S(\mathbf{x})]\right)^2 + \sum_{S\subseteq [d]: \,  |S| = r} \left(\mathbb{E}_{\mathbf{x}\sim Q}[\mathcal{A} W_S(\mathbf{x})]\right)^2}\\
   &= \sqrt{ \mathcal{S}_{k_{\leq r-1}}(\pi,Q)^2 + \sum_{S\subseteq [d]: \,  |S| = r} \left(\mathbb{E}_{\mathbf{x}\sim Q}[\mathcal{A} W_S(\mathbf{x})]\right)^2}.
\end{align*}

Supposing that $ \mathcal{S}_{k_{\leq r-1}}(\pi,Q)$ is zero if and only if $\mathbb{E}_{\mathbf{x} \sim Q}[W_S(\mathbf{x})] = \mathbb{E}_{\mathbf{x} \sim \pi}[W_S(\mathbf{x})]$ for all $|S|\leq {r-1}$, this implies that the same requirement on order up to order $r-1$ (mixed) moments holds for order $r$. We also require that $\left(\mathbb{E}_{\mathbf{x}\sim Q}[\mathcal{A} W_S(\mathbf{x})]\right)^2=0$ for all $|S|=r$. This is the same as requiring that, for all $S \subseteq [d]$ with $|S|=r$,
\begin{align*}
    0 & = \mathbb{E}_{\mathbf{x}\sim Q}[\mathcal{A} W_S(\mathbf{x})]\\
    &= \Delta_{Q-\pi}[\mathcal{A} W_S(\mathbf{x})]\\
    &= \frac{1}{d} \sum_{i \in S} \left( \Delta_{Q-\pi}[W_{S\setminus\{i\}}(\mathbf{x})]m_i - \Delta_{Q-\pi}[W_S(\mathbf{x})]\right)\\
    &= \frac{1}{d} \sum_{i \in S} - \Delta_{Q-\pi}[W_S(\mathbf{x})]\\
    &= -\frac{r}{d} \Delta_{Q-\pi}[W_S(\mathbf{x})],
\end{align*}
where the fourth line follows from $W_{S\setminus \{i\}}(\mathbf{x})$ being a monomial of order $r-1$, combined with the induction hypothesis. This holds if and only if $\mathbb{E}_{\mathbf{x}\sim Q}[W_S(\mathbf{x})] = \mathbb{E}_{\mathbf{x}\sim \pi}[W_S(\mathbf{x})]$ for $|S|=r$. This proves that for product Bernoulli $\pi$, $ \mathcal{S}_{k_{\leq r}}(\pi,Q)=0$ if and only if all (mixed) moments up to order $r$ of $\pi$ and $Q$ match.
\end{proof}

\subsection{Proof of Proposition \ref{prop:Walsh}} \label{app:proof_walsh}

\begin{proof}

The exponential Hamming kernel has been used in the kernel Stein discrepancy literature \citep[see e.g.][]{yang_goodness--fit_2018,amin_kernelized_2023}. \citet{Wynne2025} use spectral decompositions of KSD in continuous spaces. 

It is well known that every function on $\{-1,1\}^d$ can be expressed as a weighted combination of Walsh polynomials \citep{BooleanAnalysis}. A related decomposition of the exponential Hamming kernel was provided in \citet{Rudolph2024}, where it was in the context of the maximum mean discrepancy for quantum generative models. As far as we are aware, this is the first explicit spectral decomposition of a discrete KSD, and it has important consequences for interpretation, tuning and efficient approximations.

Below we provide the proof from first principles for completeness.

\subsubsection{Exponential Hamming kernel decomposition}
Define $\rho = \exp(-\lambda_0)$ so $0<\rho<1$, $a = \frac{1+\rho}{2}$ and $b=\frac{1-\rho}{2}$, so $a+b=1$ and $a-b=\rho$.

For every coordinate $j \in [d]$, we have
\begin{align*}
    x_j y_j = \begin{cases}
    1 & \text{if } x_j = y_j, \\
    -1 & \text{if } x_j \neq y_j.
\end{cases}.
\end{align*}

Since $a+b = 1$ and $a-b = \rho$, we have
\begin{align*}
    a+bx_j y_j = \begin{cases}
    1 & \text{if } x_j = y_j, \\
    \rho & \text{if } x_j \neq y_j.
\end{cases}.
\end{align*}

It is also true that
\begin{align*}
    \rho^{\mathbbm{1}(x_j\neq y_j)} = \begin{cases}
    1 & \text{if } x_j = y_j, \\
    \rho & \text{if } x_j \neq y_j.
\end{cases}.
\end{align*}

Therefore we have
\begin{align*}
    \rho^{\mathbbm{1}(x_j\neq y_j)} = a+bx_j y_j.
\end{align*}

The exponential Hamming kernel is 
\begin{align*}
    k_{\lambda_0}(\mathbf{x},\mathbf{y}) %&= \rho^{H(x,y)}\\
    &= \rho^{\sum_{j=1}^d \mathbbm{1}(x_j \neq y_j)}\\
    &= \prod_{j=1}^d \rho^{\mathbbm{1}(x_j \neq y_j)}\\
    &= \prod_{j=1}^d (a+bx_j y_j).
\end{align*}

When expanding the product, we choose either the $a$ term or the $bx_jy_j$ term. Let $S \subseteq [d]$ be the coordinates for which the second term is selected. Then
\begin{align*}
    k_{\lambda_0}(\mathbf{x},\mathbf{y})
    &= \prod_{j=1}^d (a+bx_j y_j)\\
    &= \sum_{S \subseteq [d]}\left(\prod_{j \notin S} a\right) \left(\prod_{j \in S} bx_jy_j\right).
\end{align*}

For any given $S$, $\prod_{j \notin S} a = a^{d-|S|}$ and $\prod_{j \in S} bx_jy_j = b^{|S|}\prod_{j \in S} x_j \prod_{j \in S} y_j = b^{|S|}W_S(\mathbf{x}) W_S(\mathbf{y})$, so we have that
\begin{align} \label{eqn:k_rho}
    k_{\lambda_0}(\mathbf{x},\mathbf{y}) &= \sum_{S \subseteq [d]}a^{d-|S|} b^{|S|}W_S(\mathbf{x}) W_S(\mathbf{y})\\
    &= \mathbb{E}_{S}[W_S(\mathbf{x}) W_S(\mathbf{y})],
\end{align}
where $\text{Pr}(S=\tilde{S}) = b^{|\tilde{S}|}a^{d-|\tilde{S}|}$. Now let $R = |S|$. Each of the $d$ dimensions in $S$ is included independently with probability $b$, so $R \sim \text{Binomial}(d,b)$ and $\text{Pr}(R=r) = \binom{d}{r}a^{d-r}b^r$. Grouping together polynomial order terms in \eqref{eqn:k_rho}, we have
\begin{align*} 
    k_{\lambda_0}(\mathbf{x},\mathbf{y})
    %&= \sum_{S \subseteq [d]}a^{d-|S|} b^{|S|}W_S(x) W_S(y)\\
    &= \sum_{r=0}^d a^{d-r} b^{r} \sum_{S\subseteq [d]: \,  |S|=r} W_S(\mathbf{x}) W_S(\mathbf{y})\\
    &= \sum_{r=0}^d \binom{d}{r} a^{d-r} b^{r} \frac{1}{\binom{d}{r}} \sum_{S\subseteq [d]: \,  |S|=r}  W_S(\mathbf{x}) W_S(\mathbf{y})\\
    &= \mathbb{E}_{r\sim \text{Binomial}(d,b)}[k_{=r}(\mathbf{x},\mathbf{y})],
    %&= \sum_{r=0}^d w_r k_{=r}(x,y),
\end{align*}
where the last line comes from \eqref{eqn:k_ronly}. %These are proper weights in the sense that $\sum_{r=0}^d \binom{d}{r} a^{d-r} b^{r} = (a+b)^d = 1$, so $k_{\lambda_0}(x,y)$ is a mixture of kernels. Since $W_S(x) W_S(y)$ is a positive semi-definite kernel, we have that $k_{=r}$ is positive semi-definite for all $r \in \mathbb{N}_0$ and $k_{\lambda_0}$ is also positive semi-definite.

\subsubsection{GSD with Exponential Hamming kernel}

Combining \eqref{eqn:k_rho} and \eqref{eqn:S2}, we have the GSD with an exponential Hamming kernel is
\begin{align*}
     \mathcal{S}_{k_{\lambda_0}}(\pi,Q)^2 &= \mathbb{E}_{\mathbf{x},\mathbf{y} \sim Q}\left[(\mathcal{A}_{\mathbf{x}}\mathcal{A}_{\mathbf{y}}k_{\lambda_0})(\mathbf{x},\mathbf{y})\right]\\
    &= \mathbb{E}_{\mathbf{x},\mathbf{y} \sim Q}\left[\mathcal{A}_{\mathbf{x}}\mathcal{A}_{\mathbf{y}} \sum_{S \subseteq [d]} a^{d-|S|} b^{|S|} W_S(\mathbf{x}) W_S(\mathbf{y})\right]\\
    &= \mathbb{E}_{\mathbf{x},\mathbf{y} \sim Q}\left[\sum_{S \subseteq [d]} a^{d-|S|} b^{|S|} (\mathcal{A}_{\mathbf{x}}W_S(\mathbf{x}))(\mathcal{A}_{\mathbf{y}}W_S(\mathbf{y}))\right]\\
    &= \sum_{S \subseteq [d]} a^{d-|S|} b^{|S|}\mathbb{E}_{\mathbf{x},\mathbf{y} \sim Q}\left[ \mathcal{A}_{\mathbf{x}}W_S(\mathbf{x})\mathcal{A}_{\mathbf{y}}W_S(\mathbf{y})\right]\\
    &= \sum_{S \subseteq [d]} a^{d-|S|} b^{|S|}\mathbb{E}_{\mathbf{x}}[\mathcal{A}W_S(\mathbf{x})]^2.
\end{align*}

Consider the GSD using an order-$r$ (and $r$ only) kernel, $k_{=r}$, then we have that
\begin{align*}
     \mathcal{S}_{k_{=r}}(\pi,Q)^2 &= \mathbb{E}_{\mathbf{x},\mathbf{y} \sim Q}\left[(\mathcal{A}_{\mathbf{x}}\mathcal{A}_{\mathbf{y}}k_{=r})(\mathbf{x},\mathbf{y})\right]\\
    &= \mathbb{E}_{\mathbf{x},\mathbf{y} \sim Q}\left[\mathcal{A}_{\mathbf{x}}\mathcal{A}_{\mathbf{y}} \frac{1}{ \binom{d}{r}} \sum_{S\subseteq [d]: \,  |S|=r} W_S(\mathbf{x})W_S(\mathbf{y})\right]\\
    &= \frac{1}{ \binom{d}{r}} \sum_{S\subseteq [d]: \,  |S|=r} \mathbb{E}_{\mathbf{x} \sim Q}[\mathcal{A}_{\mathbf{x}}W_S(\mathbf{x})] \mathbb{E}_{\mathbf{y} \sim Q}[\mathcal{A}_{\mathbf{y}}W_S(\mathbf{y})]\\
    &= \frac{1}{ \binom{d}{r}} \sum_{S\subseteq [d]: \,  |S|=r} \mathbb{E}_{\mathbf{x} \sim Q}[\mathcal{A}W_S(\mathbf{x})]^2,
\end{align*}
so one can also obtain the form for GSD with an exponential Hamming kernel of
\begin{align*}
     \mathcal{S}_{k_{\lambda_0}}(\pi,Q)^2 &= \mathbb{E}_{\mathbf{x},\mathbf{y} \sim Q}\left[(\mathcal{A}_{\mathbf{x}}\mathcal{A}_{\mathbf{y}}k_{\lambda_0})(\mathbf{x},\mathbf{y})\right]\\
    &= \mathbb{E}_{\mathbf{x},\mathbf{y} \sim Q}\left[\mathcal{A}_{\mathbf{x}}\mathcal{A}_{\mathbf{y}} \sum_{r=0}^d \binom{d}{r}a^{d-r}b^r k_{=r}(\mathbf{x},\mathbf{y})\right]\\
    &= \sum_{r=0}^d \binom{d}{r}a^{d-r}b^r \mathbb{E}_{\mathbf{x},\mathbf{y} \sim Q}\left[\mathcal{A}_{\mathbf{x}}\mathcal{A}_{\mathbf{y}} k_{=r}(\mathbf{x},\mathbf{y})\right]\\
    &= \sum_{r=0}^d \binom{d}{r}a^{d-r}b^r  \mathcal{S}_{k_{=r}}(\pi,Q)^2\\
    &= \mathbb{E}_{r \sim \text{Binomial}(d,b)}[ \mathcal{S}_{k_{=r}}(\pi,Q)^2].
\end{align*}

\end{proof}

\section{Bayesian Variable Selection}

\subsection{Prior Specification}
\label{app:bvs}

Consider the Gaussian linear regression model
\begin{equation}
  Y \sim \mathcal{N}_m(X\beta,\sigma^2 I_m),
\end{equation}
where $Y \in \mathbb{R}^m$, $X \in \mathbb{R}^{m\times d}$, $\beta \in \mathbb{R}^d$ and
$\sigma^2>0$.

Variable inclusion is represented by a binary vector
$\gamma=(\gamma_1,\dots,\gamma_d)\in\{0,1\}^d$, where $\gamma_j=1$ indicates that predictor $j$
is included. Let $|\gamma| = \sum_{j=1}^d \gamma_j$. Conditional on $\gamma$, the
submodel is
\begin{equation}
  Y \mid \beta_\gamma,\sigma^2,\gamma \sim \mathcal{N}_m(X_\gamma \beta_\gamma,\sigma^2 I_m),
\end{equation}
where $X_\gamma \in \mathbb{R}^{m\times |\gamma|}$ contains the columns of $X$ for the active
predictors and $\beta_\gamma \in \mathbb{R}^{|\gamma|}$.

We place independent Bernoulli priors on the inclusion indicators,
\begin{equation}
  \gamma_j \overset{\text{iid}}{\sim} \mathrm{Bernoulli}(h), \qquad j=1,\dots,d,
  \qquad\text{so that}\qquad
  p(\gamma) = h^{|\gamma|}(1-h)^{d-|\gamma|},
  \label{eqn:bvs-gamma-prior}
\end{equation}
with $h = 1/d$ \citep{chipman_practical_2001}. For the model parameters we use the
normal--inverse-gamma $g$-prior
\begin{equation}
  \beta_\gamma \mid \sigma^2,\gamma \sim \mathcal{N}\big(0,\,\sigma^2 c\,(X_\gamma^\top X_\gamma)^{-1}\big),
  \qquad
  \sigma^2 \sim \mathrm{IG}\!\left(\frac{\nu}{2},\frac{\nu\lambda}{2}\right),
  \label{eqn:bvs-param-prior}
\end{equation}
where $c=10^{3}$ and $\nu=\lambda=1$. 

The rows of $X$ are drawn independently from $\mathcal{N}_d(0,\Sigma)$ and $Y = X\beta^\ast + \varepsilon$ with $\varepsilon\sim\mathcal{N}_m(0,I_m)$, where $m=100$, $d=10$ and $\beta^\ast = \mathrm{SNR}\sqrt{\log d / m}\,\beta_0$ with $\mathrm{SNR}=2$. The scenarios differ in $\Sigma$ and $\beta_0$: (i) $\Sigma=I_d$, $\beta_0=(2,-3,0,-3,3,0,\ldots,0)$; (ii) correlation $-0.4$ within the blocks $\{1,2,3\}$ and $\{4,5,6\}$, $\beta_0=(-1,3,2,-2,3,1,0,\ldots,0)$; (iii) $\Sigma_{12}=\Sigma_{21}=0.99$, $\beta_0=(3,0,\ldots,0)$. In (ii) and (iii), the remaining entries of $\Sigma$ are those of $I_d$.

Integrating out $(\beta_\gamma,\sigma^2)$ gives the unnormalised posterior over models,
\begin{equation}
  \tilde\pi(\gamma)
  \;=\;
  p(\gamma)\,(1+c)^{-|\gamma|/2}
  \left(
    \nu\lambda + Y^\top Y
    - \frac{c}{1+c}\,
      Y^\top X_\gamma (X_\gamma^\top X_\gamma)^{-1} X_\gamma^\top Y
  \right)^{-(m+\nu)/2},
  \label{eqn:bvs-target}
\end{equation}
so that the target is $\pi(\gamma \mid Y) \propto \tilde\pi(\gamma)$ on $\{0,1\}^d$. For the
empty model ($|\gamma| = 0$), the quadratic term is zero. The normalising constant requires a sum
over all $2^d$ models and is intractable for large $d$. The single-site conditionals
$\pi(\gamma_j \mid \gamma_{-j}, Y)$ needed by the Gibbs--Stein operator involve only ratios of
\eqref{eqn:bvs-target} between $\gamma$ and its one-flip neighbour, and so can be computed without
the normalising constant. Write
\[
  S(\gamma) \;=\; \nu\lambda + Y^\top Y
  - \frac{c}{1+c}\,Y^\top X_\gamma (X_\gamma^\top X_\gamma)^{-1} X_\gamma^\top Y,
\]
so that $\tilde\pi(\gamma) = p(\gamma)(1+c)^{-|\gamma|/2} S(\gamma)^{-(m+\nu)/2}$. For each $j$,
let $\gamma^{j,1}$ and $\gamma^{j,0}$ denote $\gamma$ with $\gamma_j$ set to $1$ and $0$
respectively. The single-site conditionals are then
\begin{equation}
  \pi(\gamma_j = 1 \mid \gamma_{-j}, Y)
  \;=\;
  \left[\,1 + \frac{1-h}{h}\,(1+c)^{1/2}
  \left(\frac{S(\gamma^{j,1})}{S(\gamma^{j,0})}\right)^{(m+\nu)/2}\right]^{-1},
  \label{eqn:bvs-conditional}
\end{equation}
with $\pi(\gamma_j = 0 \mid \gamma_{-j}, Y) = 1 - \pi(\gamma_j = 1 \mid \gamma_{-j}, Y)$. These
involve only a ratio of \eqref{eqn:bvs-target} between $\gamma$ and its one-flip neighbour, so the
normalising constant cancels. Given $(X_\gamma^\top X_\gamma)^{-1}$, all $d$ values
$S(\gamma^{j,1})$ and $S(\gamma^{j,0})$ can be obtained by rank-one updates and downdates, at a
cost of $O(d\,|\gamma| + |\gamma|^2)$ per coordinate, without refactorising. The flip rates
entering the Gibbs--Stein operator are
$q_j(\gamma) = d^{-1}\,\pi(1-\gamma_j \mid \gamma_{-j}, Y)$.

\subsection{Additional Plots}
\label{app:bvs-extra-plots}

\begin{figure}[h]
  \centering
  \includegraphics[width=0.8\textwidth]{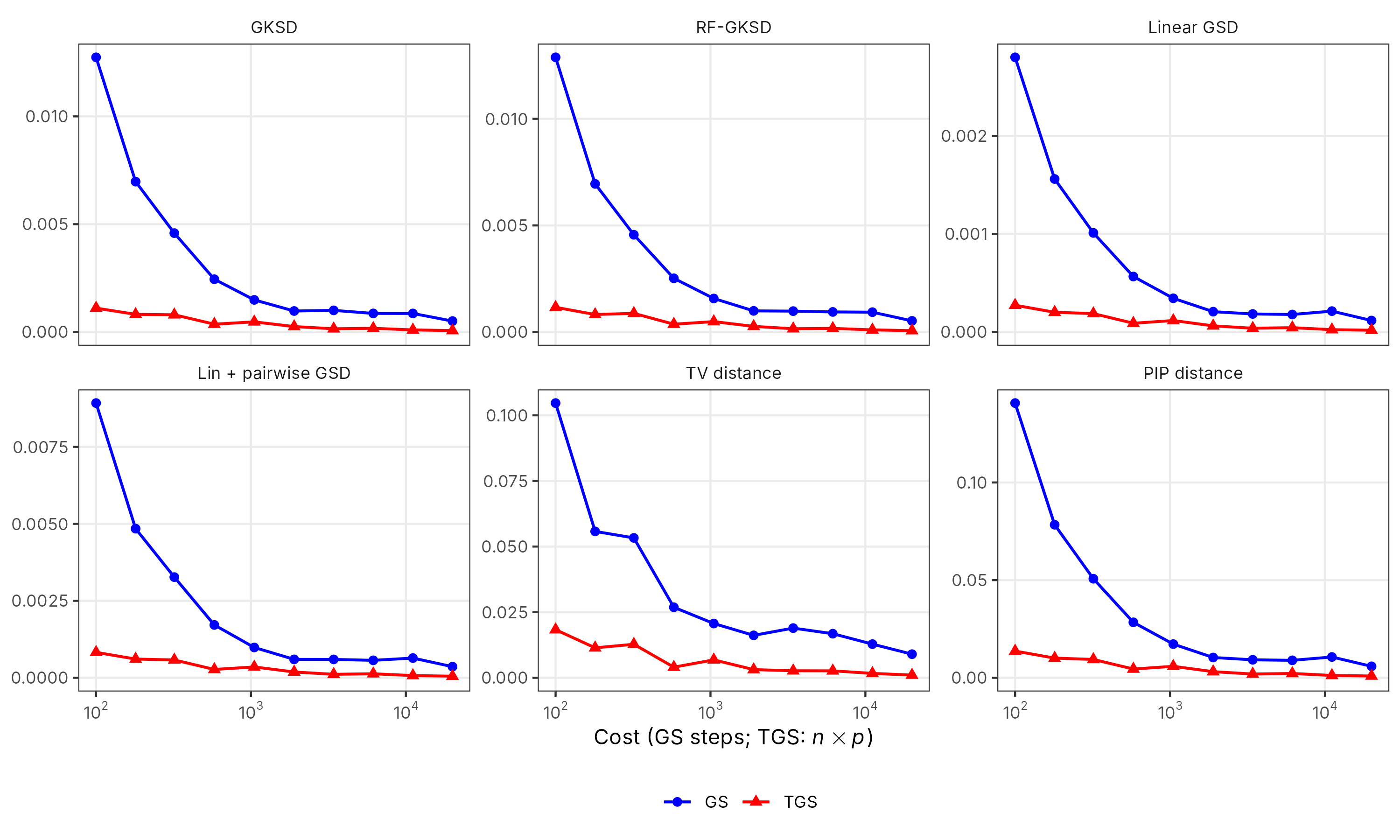}
  \caption{Scenario 1. Diagnostics for GS (blue) and TGS (red) against cost in GS iterations.}
  \label{fig:bvs-s1}
\end{figure}

\begin{figure}[H]
  \centering
  \includegraphics[width=0.8\textwidth]{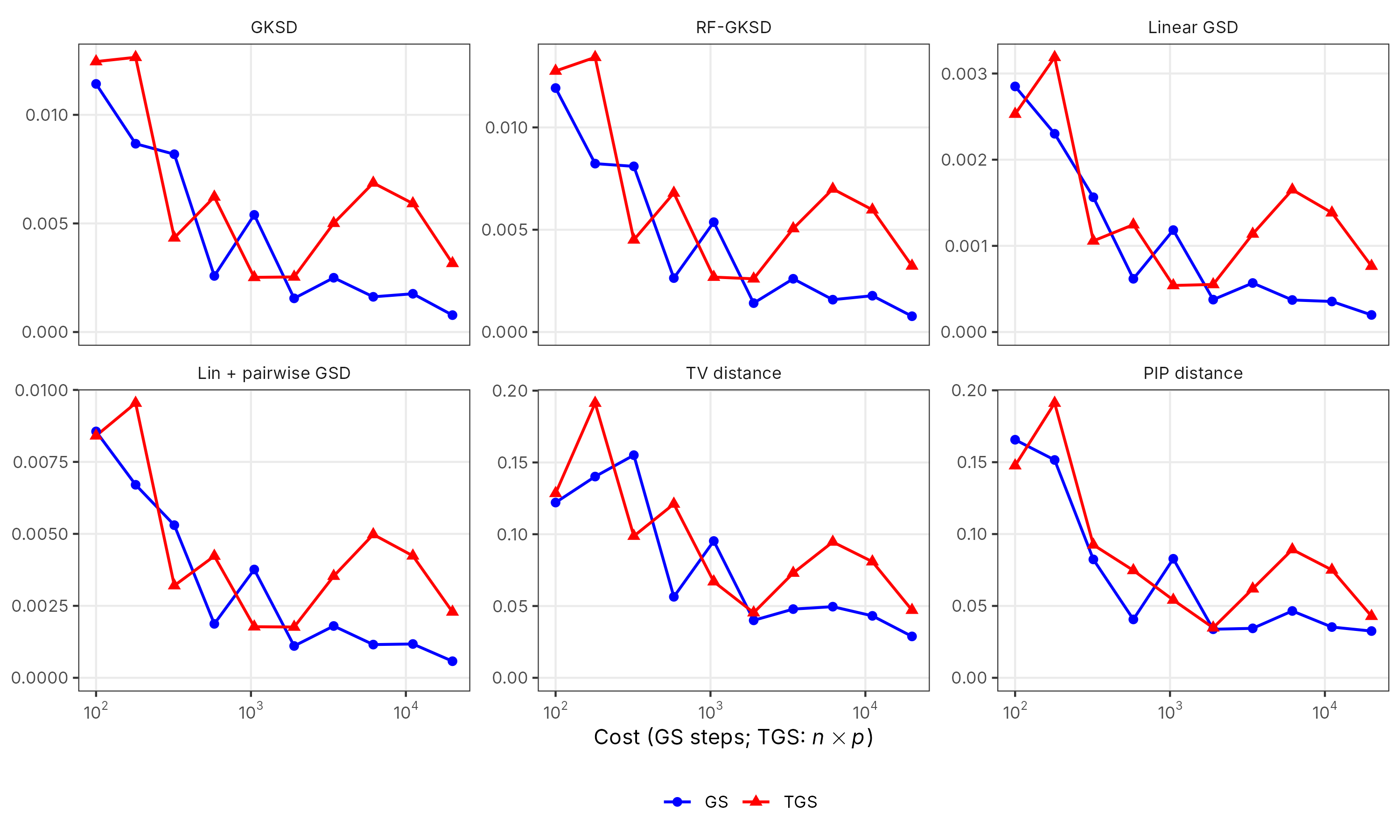}
  \caption{Scenario 2. Diagnostics for GS (blue) and TGS (red) against cost.}
  \label{fig:bvs-s2}
\end{figure}

\begin{figure}[H]
  \centering
  \includegraphics[width=0.8\textwidth]{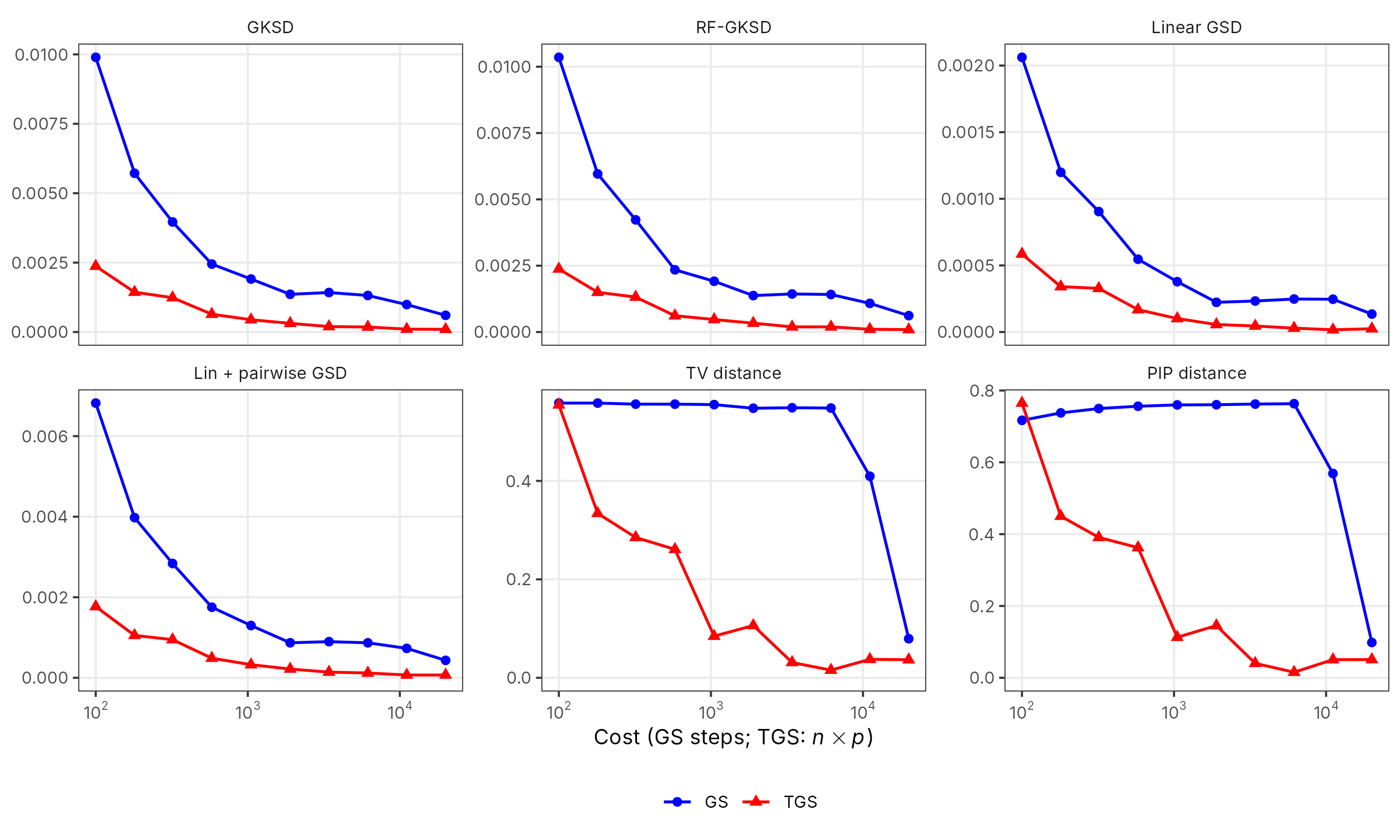}
  \caption{Scenario 3. Diagnostics for GS (blue) and TGS (red) against cost.}
  \label{fig:bvs-s3}
\end{figure}

Figures~\ref{fig:bvs-s1}--\ref{fig:bvs-s3} show the six diagnostics against computational cost. All proposed discrepancies consistently rank TGS above GS, as expected from the discrepancies to the ground truth, but the extent to which they are favoured is much less than expected in Scenario 3.

\end{document}